\ifdefined\reviewcopy
  \documentclass[11pt,journal,letterpaper,onecolumn,draftclsnofoot]{IEEEtran}
\else
  \documentclass[10pt,journal,letterpaper,twocolumn]{IEEEtran}
\fi

\usepackage[T1]{fontenc}
\usepackage{amsmath}
\usepackage{newtxmath}
\usepackage{microtype}
\usepackage{cite}
\usepackage{tikz}
\ifCLASSOPTIONtwocolumn
  \usepackage{balance}
\fi
\usepackage[hidelinks,bookmarksnumbered]{hyperref}
\hypersetup{
  pdftitle={A 2/3 Kraft Bound and Redundancy Guarantees for Binary Fix-Free Codes},
  pdfsubject={Prescribed lengths, mean redundancy, and maximum pointwise redundancy},
  pdfkeywords={Fix-free codes, Kraft inequality, bipartite matching, pointwise redundancy}
}

\newcommand{\ieeedoi}[1]{doi: \href{https://doi.org/10.1109/#1}{10.1109/\allowbreak #1}}
\newtheorem{theorem}{Theorem}
\newtheorem{lemma}{Lemma}
\newtheorem{corollary}{Corollary}
\newtheorem{conjecture}{Conjecture}
\newtheorem{definition}{Definition}
\newcommand{\statementlabel}[1]{\phantomsection\label{#1}}
\newcommand{\bits}{\{0,1\}}
\title{A $2/3$ Kraft Bound and Redundancy Guarantees\\for Binary Fix-Free Codes}
\author{Kamila~Szewczyk%
\thanks{K. Szewczyk is with the Algorithmic Bioinformatics group, Department of Computer Science, and with the Department of Mathematics, Saarland University, 66123 Saarbr\"ucken, Germany (e-mail: szewczyk@cs.uni-saarland.de).}}
\begin{document}
\maketitle

\begin{abstract}
A binary code is fix-free if no word is a prefix or
a suffix of another. We prove that every list of positive
integer lengths with Kraft sum at most $2/3$ admits such a
code. For $m$ prescribed lengths we construct a compact
representation of the code in $\mathcal O(m\log^2 m)$ time.
For any finite source we obtain a code with mean redundancy
at most one bit and pointwise redundancy below $\log_2 3$
bits for every symbol of positive probability. The same code has mean redundancy below
$p_1+0.6711$ bits, where $p_1$ is the largest symbol
probability.
\end{abstract}


\section{Introduction}\label{sec:intro}

\subsection{Binary Codes}

\IEEEPARstart{L}{et} $\Sigma:=\bits$ and let $\varepsilon$ denote the empty word.
Put $\Sigma^*:=\bigcup_{s\ge0}\Sigma^s$ and
$\Sigma^+:=\Sigma^*\setminus\{\varepsilon\}$. For
$U,V\subseteq\Sigma^*$ write $UV:=\{uv:u\in U,\ v\in V\}$,
identifying a word with its singleton in concatenations.
A \emph{binary code} is a set $\mathcal C\subseteq\Sigma^+$.
Each $x\in\mathcal C$ is a \emph{codeword}. For $s\ge1$ put
\[
 \mathcal C_s:=\mathcal C\cap\Sigma^s,\qquad
 n_s(\mathcal C):=|\mathcal C_s|.
\]
We call $n_s(\mathcal C)$ the \emph{multiplicity} of length $s$.
We use the following definitions.
\[
\begin{aligned}
 \mathcal C\text{ is \emph{prefix-free}} &\iff \mathcal C\cap\mathcal C\Sigma^+=\varnothing,\\
 \mathcal C\text{ is \emph{suffix-free}} &\iff \mathcal C\cap\Sigma^+\mathcal C=\varnothing,\\
 \mathcal C\text{ is \emph{fix-free}} &\iff \mathcal C\cap(\mathcal C\Sigma^+\cup\Sigma^+\mathcal C)=\varnothing.
\end{aligned}
\]

Let $\boldsymbol n=(n_s)_{s\ge1}$ be a finitely supported
sequence of prescribed multiplicities $n_s\in\mathbb Z_{\ge0}$.
We say that $\mathcal C$ \emph{realizes} $\boldsymbol n$ if
$n_s(\mathcal C)=n_s$ for every $s\ge1$.
Let $\omega(x):=2^{-|x|}$ be the \emph{mass} of a word.
The \emph{Kraft sum} of $\mathcal C$ is
\begin{equation}
  K(\mathcal C):=\sum_{x\in\mathcal C}\omega(x)=\sum_{s\ge1}n_s(\mathcal C)2^{-s}.
\end{equation}
The \emph{Kraft sum} of $\boldsymbol n$ is
\begin{equation}
 K(\boldsymbol n):=\sum_{s\ge1}n_s2^{-s}.
\end{equation}

\begin{theorem}[Kraft, McMillan {\cite{kraft,mcmillan}}]\statementlabel{th:kraft}
The following conditions are equivalent.
\begin{enumerate}
\item $K(\boldsymbol n)\le1$.
\item Some prefix-free code realizes $\boldsymbol n$.
\item Some suffix-free code realizes $\boldsymbol n$.
\end{enumerate}
\end{theorem}

Let $\mathcal C$ be fix-free with $n_1(\mathcal C)=1$.
By symmetry assume $\mathcal C_1=\{0\}$. For $s\ge2$,
$\mathcal C_s\subseteq 1\Sigma^{s-2}1$, so
$n_s(\mathcal C)\le2^{s-2}$. Hence no fix-free code
realizes $\boldsymbol n$ with
\[
 n_1=1,\quad n_s=2^{s-2}+1,\quad n_j=0\quad(j\notin\{1,s\}).
\]
For these multiplicities,
\[
 K(\boldsymbol n)=\tfrac34+2^{-s}\to(3/4)^+
 \qquad(s\to\infty).
\]
This motivates the Kraft-$3/4$ conjecture of Ahlswede,
Balkenhol and Khachatrian.

\begin{conjecture}[Kraft-$3/4$ conjecture \cite{abk}]
  If $K(\boldsymbol n)\le3/4$, a fix-free code realizes $\boldsymbol n$.
\end{conjecture}

Various special cases of this unsolved conjecture have been investigated in the
literature \cite{kz,cz,gs}. Known sufficient bounds include the following two
theorems.

\begin{theorem}[Ahlswede, Balkenhol, Khachatrian \cite{abk}]
  If $K(\boldsymbol n)\le1/2$, a fix-free code realizes $\boldsymbol n$.
\end{theorem}

\begin{theorem}[Yekhanin \cite{yekhanin}]
  If $K(\boldsymbol n)\le5/8$, a fix-free code realizes $\boldsymbol n$.
\end{theorem}

\begin{theorem}[Main result]\statementlabel{th:main}
  If $K(\boldsymbol n)\le2/3$, a fix-free code realizes $\boldsymbol n$.
\end{theorem}

\subsection{Available Words}

Fix $s\ge1$ and a fix-free code $\mathcal C$ with $|x|<s$
for every $x\in\mathcal C$. The sets of $s$-bit words having
a codeword as a prefix or suffix, respectively, are
\[
\begin{aligned}
 \mathcal P_s(\mathcal C)&:=\bigcup_{x\in\mathcal C}x\Sigma^{s-|x|},\\
 \mathcal S_s(\mathcal C)&:=\bigcup_{x\in\mathcal C}\Sigma^{s-|x|}x.
\end{aligned}
\]
A word $y\in\Sigma^s$ is \emph{available} if
$\mathcal C\cup\{y\}$ is fix-free. Thus the set of available words is
\[
 \mathcal A_s(\mathcal C):=\Sigma^s\setminus(\mathcal P_s(\mathcal C)\cup\mathcal S_s(\mathcal C)).
\]
Each union defining $\mathcal P_s(\mathcal C)$ or $\mathcal S_s(\mathcal C)$ is
disjoint by fix-freeness. With $\mu:=K(\mathcal C)$,
\[
\begin{aligned}
 |\mathcal P_s(\mathcal C)|=|\mathcal S_s(\mathcal C)|&=2^s\mu,\\
 2^{-s}|\mathcal A_s(\mathcal C)|&=1-2\mu+2^{-s}|\mathcal P_s(\mathcal C)\cap \mathcal S_s(\mathcal C)|.
\end{aligned}
\]
For $s=1$ we have $\mathcal C=\varnothing$. Define the truncation
\[
 \boldsymbol n_{<s}:=(n_1,\ldots,n_{s-1},0,0,\ldots).
\]
If $\mathcal C$ realizes $\boldsymbol n_{<s}$, then
\[
 K(\boldsymbol n)-\mu=\sum_{j\ge s}n_j2^{-j}\ge n_s2^{-s}.
\]
Thus for $K(\boldsymbol n)\le1/2$,
\[
 2^{-s}|\mathcal A_s(\mathcal C)|\ge1-2\mu
 \ge K(\boldsymbol n)-\mu\ge n_s2^{-s}.
\]
For any $W\subseteq\mathcal A_s(\mathcal C)$ with $|W|=n_s$,
$\mathcal C\cup W$ is fix-free and realizes $\boldsymbol n_{<s+1}$.

\emph{Example.}
Take $(n_2,n_4,n_5)=(1,4,5)$, with all other $n_j=0$.
Then $K(\boldsymbol n)=21/32$. Both choices of $\mathcal C_4$
below give a fix-free $\mathcal C=\{00\}\cup\mathcal C_4$ with
\[
 \mu=\tfrac12,\qquad |\mathcal A_5(\mathcal C)|=|\mathcal P_5(\mathcal C)\cap \mathcal S_5(\mathcal C)|.
\]
\begin{center}
\begin{tabular}{@{}lcc@{}}
$\mathcal C_4$ & $|\mathcal A_5(\mathcal C)|$ & $|\mathcal A_5(\mathcal C)|\ge n_5$\\
\hline
$\{0101,0111,1001,1101\}$ & 4 & no\\
$\{0101,0111,1010,1011\}$ & 9 & yes
\end{tabular}
\end{center}

Only the second choice permits all five required words of length five.
Sections~\ref{sec:pairs}--\ref{sec:induction} prove
Theorem~\ref{th:main} by controlling the number of available words.
Section~\ref{sec:algorithm} constructs a compact representation
of $m$ codewords in $\mathcal O(m\log^2 m)$ time.
Section~\ref{sec:redundancy} bounds mean and pointwise redundancy.

\section{Counting Choices}\label{sec:pairs}

\subsection{Free and Closed Ends}

Fix $n\ge2$ and a fix-free code $\mathcal C$ with
$|x|<n$ for all $x\in\mathcal C$. Put $\mu:=K(\mathcal C)$. For $u\in\Sigma^{n-2}$,
the admissible first and last bits form the sets
\[
\begin{aligned}
 \mathcal L_{\mathcal C}(u)&:=\{a\in\Sigma:au\notin\mathcal C\Sigma^*\},\\
 \mathcal R_{\mathcal C}(u)&:=\{b\in\Sigma:ub\notin\Sigma^*\mathcal C\},\\
 l_{\mathcal C}(u)&:=|\mathcal L_{\mathcal C}(u)|,\qquad r_{\mathcal C}(u):=|\mathcal R_{\mathcal C}(u)|.
\end{aligned}
\]
Since every earlier word has length at most $n-1$,
\[
 aub\in \mathcal A_n(\mathcal C)\iff a\in \mathcal L_{\mathcal C}(u)\ \text{and}\ b\in \mathcal R_{\mathcal C}(u).
\]
Thus $u$ occurs in exactly $l_{\mathcal C}(u)r_{\mathcal C}(u)$ available words.
Counting $aub\in\Sigma^n$ with $b$ unrestricted in the
first sum and $a$ unrestricted in the second gives
\[
\begin{aligned}
 2\sum_u l_{\mathcal C}(u)&=2^n-|\mathcal P_n(\mathcal C)|=2^n(1-\mu),\\
 2\sum_u r_{\mathcal C}(u)&=2^n-|\mathcal S_n(\mathcal C)|=2^n(1-\mu).
\end{aligned}
\]
Let $U\sim\operatorname{Unif}(\Sigma^{n-2})$ and put
$l:=l_{\mathcal C}(U)$, $r:=r_{\mathcal C}(U)$.
Then $\mathbb E[l]=\mathbb E[r]=2(1-\mu)$. The available mass
$G_n(\mathcal C):=2^{-n}|\mathcal A_n(\mathcal C)|$ satisfies
\begin{equation}\label{eq:identity}
 4G_n(\mathcal C)=\mathbb E[lr]=3-4\mu+\mathbb E[(l-1)(r-1)].
\end{equation}

Call an end \emph{free} if both continuation bits are admissible and
\emph{closed} if neither is. The expected numbers of free and
closed ends of $\mathcal C$ are, respectively,
\begin{equation}\label{eq:theta}
\begin{aligned}
 F(\mathcal C)&:=\Pr(l=2)+\Pr(r=2),\\
 Z(\mathcal C)&:=\Pr(l=0)+\Pr(r=0).
\end{aligned}
\end{equation}
Only $(l,r)=(0,2)$ or $(2,0)$ gives a negative product
in \eqref{eq:identity}. It equals $-1$ on this event, whose
probability is at most $\min\{F(\mathcal C),Z(\mathcal C)\}$. Hence
\begin{equation}\label{eq:room}
 G_n(\mathcal C)\ge\tfrac34-\mu-\tfrac14\min\{F(\mathcal C),Z(\mathcal C)\}.
\end{equation}
Moreover,
\begin{equation}\label{eq:balance}
 F(\mathcal C)-Z(\mathcal C)=\mathbb E[l+r-2]=2-4\mu.
\end{equation}
By \eqref{eq:room}, $\min\{F(\mathcal C),Z(\mathcal C)\}\le1/3$ implies $G_n(\mathcal C)\ge2/3-\mu$.
For $c\in\Sigma$,
\[
 \mathcal L_{\mathcal C}(uc)=\mathcal L_{\mathcal C}(u),\qquad
 \mathcal R_{\mathcal C}(cu)=\mathcal R_{\mathcal C}(u).
\]
Thus $F(\mathcal C)$ and $Z(\mathcal C)$ are independent of
$n$ whenever $|x|<n$ for all $x\in\mathcal C$.
For finite fix-free $\mathcal C\subseteq\mathcal C'$,
comparison at a common length gives
\[
 F(\mathcal C')\le F(\mathcal C),\qquad
 Z(\mathcal C')\ge Z(\mathcal C).
\]
At $\mu=1/2$, \eqref{eq:balance} gives $F(\mathcal C)=Z(\mathcal C)$.
It therefore suffices to keep $Z(\mathcal C)\le1/3$ until
the mass reaches $1/2$.

\subsection{Erasures}

For $a,b\in\Sigma$ and $v\in\Sigma^*$, define the
\emph{prefix} and \emph{suffix erasures} $P^-,S^-:\Sigma^+\to\Sigma^*$
by $P^-(av):=v$ and $S^-(vb):=v$, respectively.

For $w=aub\in\mathcal A_n(\mathcal C)$, an erasure is \emph{free} iff
both values of the deleted bit are admissible, i.e.,
\[
\begin{aligned}
 P^-(w)\text{ is free}&\iff P^-(w)\in
 \{v\in\Sigma^{n-1}:\Sigma v\cap\mathcal P_n(\mathcal C)=\varnothing\},\\
 S^-(w)\text{ is free}&\iff S^-(w)\in
 \{v\in\Sigma^{n-1}:v\Sigma\cap\mathcal S_n(\mathcal C)=\varnothing\}.
\end{aligned}
\]
The number of free erasures is
\[
 t_{\mathcal C}(w):=
 \mathbf 1_{\{\mathcal L_{\mathcal C}(u)=\Sigma\}}+
 \mathbf 1_{\{\mathcal R_{\mathcal C}(u)=\Sigma\}}.
\]

\begin{lemma}\statementlabel{lem:erasures}
Let $W\subseteq\mathcal A_n(\mathcal C)$ and $\mathcal C':=\mathcal C\cup W$.
If $P^-$ and $S^-$ are injective on $W$, then
\[
 Z(\mathcal C')-Z(\mathcal C)
 =2^{1-n}\sum_{w\in W}(2-t_{\mathcal C}(w)).
\]
\end{lemma}

\begin{IEEEproof}
At length $n+1$, injectivity gives, for each $w=aub\in W$,
\[
\begin{aligned}
 \mathcal L_{\mathcal C'}(ub)&=\mathcal L_{\mathcal C}(u)\setminus\{a\},\\
 \mathcal R_{\mathcal C'}(au)&=\mathcal R_{\mathcal C}(u)\setminus\{b\}.
\end{aligned}
\]
Both original sets are nonempty. Exactly
$2-t_{\mathcal C}(w)$ become empty. No other arguments of
$\mathcal L_{\mathcal C}$ or $\mathcal R_{\mathcal C}$ are
affected by $w$ at this length. Summing their contributions
$2^{1-n}$ in \eqref{eq:theta} gives the claim.
\end{IEEEproof}

\begin{corollary}\statementlabel{cor:erasures}
In Lemma~\ref{lem:erasures}, let $j\in\{1,2\}$.
If $t_{\mathcal C}(w)\ge j$ for all $w\in W$, then
$Z(\mathcal C')-Z(\mathcal C)\le2(2-j)K(W)$.
\end{corollary}

To see the role of $1/3$, let $\mathcal D$ be a finite
fix-free code with $K(\mathcal D)=1/2$ and no word of
length one. For $n\ge2$ put
\[
 \mathcal D_{<n}:=\bigcup_{1\le j<n}\mathcal D_j,\quad
 W_n:=\{w\in\mathcal D_n:t_{\mathcal D_{<n}}(w)=1\}.
\]
Suppose both erasures are injective on each $\mathcal D_n$
and $t_{\mathcal D_{<n}}(w)\ge1$ for every $w\in\mathcal D_n$.
Summing Lemma~\ref{lem:erasures} over lengths gives
\[
 Z(\mathcal D)=2\sum_{n\ge2}K(W_n).
\]
Thus two free erasures on words of total mass at least
$1/3$ imply $Z(\mathcal D)\le2(1/2-1/3)=1/3$.
If $\mathcal D$ contains a one-bit word, then $K(\mathcal D)=1/2$
forces $|\mathcal D|=1$ and $Z(\mathcal D)=0$.

\subsection{\texorpdfstring{$\tau$}{tau}-Systems}

For $E\in\{P^-,S^-\}$ put $E(\mathcal C):=\{E(x):x\in\mathcal C\}$.
For $w=aub\in\mathcal A_n(\mathcal C)$,
\[
 t_{\mathcal C}(w)=2
 \iff
 \begin{cases}
 ub\notin P^-(\mathcal C)\Sigma^*,\\
 au\notin\Sigma^*S^-(\mathcal C).
 \end{cases}
\]
The pair $(P^-(w),S^-(w))=(ub,au)$ has common overlap
$u\in\Sigma^{n-2}$.

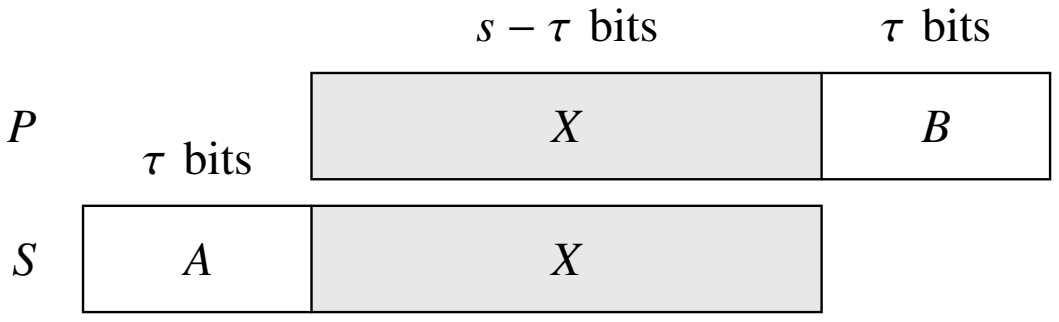
\begin{figure}[!ht]
\centering
\begin{tikzpicture}[x=1pt,y=1pt,font=\small,line width=0.45pt]
  \node[anchor=east] at (-5,35) {$P$};
  \node[anchor=east] at (-5,10) {$S$};
  \foreach \y in {0,25}{
    \filldraw[fill=black!9] (43,\y) rectangle (139,\y+20);
    \node at (91,\y+10) {$X$};
  }
  \draw (43,0) -- (0,0) -- (0,20) -- (43,20);
  \draw (139,25) -- (182,25) -- (182,45) -- (139,45);
  \node at (21.5,10) {$A$};
  \node at (160.5,35) {$B$};
  \node at (91,54) {$s-\tau$ bits};
  \node at (160.5,54) {$\tau$ bits};
  \node at (21.5,29) {$\tau$ bits};
\end{tikzpicture}
\caption{A pair $P=XB$, $S=AX$ of length $s\ge\tau$ with overlap $X$.}
\label{fig:overlap}
\end{figure}

\begin{definition}\statementlabel{def:system}
Let $\tau,s_1,\ldots,s_m\in\mathbb Z_{\ge0}$. A
\emph{$\tau$-system} for $(s_i)_{i=1}^m$ is a family
$(P_i,S_i)_{i=1}^m$ with $P_i,S_i\in\Sigma^{s_i}$ satisfying
\begin{enumerate}
\item $P_j\notin P_i\Sigma^*$ for $i\ne j$,
\item $S_j\notin\Sigma^*S_i$ for $i\ne j$,
\item $P_i=X_iB_i$ and $S_i=A_iX_i$ for some
$A_i,B_i,X_i\in\Sigma^*$ with $|X_i|=\max\{s_i-\tau,0\}$.
\end{enumerate}
We call $X_i$ the \emph{overlap} (Fig.~\ref{fig:overlap}).
The mass of $\mathcal T:=((P_i,S_i))_{i=1}^m$ is
$K(\mathcal T):=\sum_{i=1}^m2^{-s_i}$.
\end{definition}

For $\tau=0$, $P_i=S_i$ and the two conditions on distinct
indices give a fix-free code for positive lengths. For
$s_i\le\tau$, $X_i=\varepsilon$.

\emph{Example.} Erasing the end bits of $00,0110,1111$
gives a $1$-system for $(1,3,3)$.
\[
\begin{array}{c|ccc}
 w&P^-(w)&S^-(w)&X\\ \hline
 00&0&0&\varepsilon\\
 0110&110&011&11\\
 1111&111&111&11
\end{array}
\]

\subsection{Inductive Construction}\label{sec:shortening}

Let $|w_i|\ge2$ for $1\le i\le m$. If
$(P^-(w_i),S^-(w_i))_{i=1}^m$ is a $1$-system, then
each $w_i$ has two free erasures relative to
$\{w_j:|w_j|<|w_i|\}$. Both erasure maps are injective
on each length class. Starting with $\mathcal C=\varnothing$,
inserting one length class at a time in increasing order
therefore preserves $Z(\mathcal C)=0$ by Corollary~\ref{cor:erasures}.
We therefore seek a $0$-system with prescribed erasures.
The following lemma extends this construction to every
$\tau\ge0$.

\begin{lemma}\statementlabel{lem:lift}
Let $\tau\ge0$ and $s_1,\ldots,s_m\ge1$ be integers.
Given a $(\tau+1)$-system
$(P'_i,S'_i)_{i=1}^m$ for $(s_i-1)_{i=1}^m$, there exists
a $\tau$-system $(P_i,S_i)_{i=1}^m$ for $(s_i)_{i=1}^m$ with
\[
 P^-(P_i)=P'_i,\qquad S^-(S_i)=S'_i\quad(1\le i\le m).
\]
\end{lemma}

\begin{IEEEproof}
Fix $i$ and omit its subscript. The prescribed overlap
of $(P',S')$ has length
\[
 \max\{(s-1)-(\tau+1),0\}=\max\{s-\tau-2,0\}.
\]
If $s\ge\tau+2$, denote this overlap by $u$. Then
\[
 P'=ubB,\qquad S'=Aau,\qquad a,b\in\Sigma,\quad A,B\in\Sigma^\tau.
\]
Set
\begin{equation}\label{eq:lift}
 (P,S):=
 \begin{cases}
  (aP',S'b),&s\ge\tau+2,\\
  (0P',S'0),&s\le\tau+1.
 \end{cases}
\end{equation}
The required overlap is $aub$ for $s\ge\tau+2$, $0$ for
$s=\tau+1$, and $\varepsilon$ for $s\le\tau$.
For $i\ne j$ and $v\in\Sigma^*$, deleting the first bit
of each $P$ or the last bit of each $S$ gives
\[
\begin{aligned}
 P_j=P_iv&\implies P'_j=P'_iv,\\
 S_j=vS_i&\implies S'_j=vS'_i.
\end{aligned}
\]
Both conclusions contradict Definition~\ref{def:system}
for the given $(\tau+1)$-system.
\end{IEEEproof}

Let $1\le s_1\le\cdots\le s_m$ and $K:=\sum_i2^{-s_i}\ge1/3$.
To maintain $Z(\mathcal C)=0$ until the mass reaches $1/3$,
we apply Lemma~\ref{lem:lift} to the first $k$ entries, where
\[
 k:=\min\Bigl\{j:\sum_{i=1}^j2^{-s_i}\ge\tfrac13\Bigr\},
 \qquad J:=s_k,\qquad \beta:=\sum_{i=1}^k2^{-s_i}.
\]
Since $\beta-2^{-J}<1/3\le\beta$ and $2^J\beta$ is integral,
\begin{equation}\label{eq:beta}
 \beta=2^{-J}\left\lceil 2^J/3\right\rceil,\qquad
 \tfrac13\le\beta\le\tfrac12.
\end{equation}
The shortened list $(s_i-1)_{i=1}^k$ has maximum length
$J-1$ and Kraft sum
\[
 \sum_{i=1}^k2^{-(s_i-1)}
 =2\beta
 =2^{-(J-1)}\left\lceil\tfrac23\,2^{J-1}\right\rceil.
\]
For example, $(2,4,4)$ gives $(1,3,3)$ with mass
$2\beta=3/4>2/3$. Thus induction requires the following
rounded bound.

\begin{theorem}[Existence of $\tau$-systems]\statementlabel{th:aux}
Let $s_1,\ldots,s_m$ be nonnegative integers, $m\ge1$,
and $L:=\max_i s_i$. For every integer $\tau\ge0$, the list
admits a $\tau$-system if
\begin{equation}\label{eq:ceiling}
 K:=\sum_{i=1}^m2^{-s_i}\le 2^{-L}\left\lceil\tfrac23\,2^L\right\rceil.
\end{equation}
\end{theorem}

We prove Theorem~\ref{th:aux} in Section~\ref{sec:induction} by induction on $L$.
For now, assume \eqref{eq:ceiling}. For $1\le n\le L$ put
\[
 \mu:=\sum_{i:s_i<n}2^{-s_i},\qquad d:=|\{i:s_i=n\}|.
\]
Let $\mathcal T$ be a $\tau$-system on the entries below $n$.
Define $G_n(\mathcal T)$ as the maximum total mass of
length-$n$ pairs that extend $\mathcal T$ to a $\tau$-system
while keeping all earlier pairs fixed.
Since $2^L(\mu+G_n(\mathcal T))$ is integral,
\begin{equation}\label{eq:roundcapacity}
\begin{aligned}
 G_n(\mathcal T)\ge\tfrac23-\mu
 &\implies \mu+G_n(\mathcal T)\ge 2^{-L}\left\lceil\tfrac23\,2^L\right\rceil\\
 &\implies \mu+G_n(\mathcal T)\ge K\ge\mu+d2^{-n}\\
 &\implies 2^nG_n(\mathcal T)\ge d.
\end{aligned}
\end{equation}
For $(1,3,3)$ at $n=3$, $\mu=1/2$ and $d=2$. In this case
\[
 G_3(\mathcal T)\ge1/6\implies
 8G_3(\mathcal T)\ge\lceil 8/6\rceil=2.
\]

\section{Matchings in Colored Bipartite Graphs}\label{sec:local}

Fix $n\ge\tau+2$. Let $\mathcal T=((P_i,S_i))_i$ be a
$\tau$-system with $s_i<n$ for every $i$, and put $\mu:=K(\mathcal T)$.
For $v,w\in\Sigma^*$ define
\[
\begin{aligned}
 \mathcal L_{\mathcal T}(v)&:=\{a\in\Sigma:av\notin\textstyle\bigcup_i P_i\Sigma^*\},\\
 \mathcal R_{\mathcal T}(w)&:=\{b\in\Sigma:wb\notin\textstyle\bigcup_i\Sigma^*S_i\}.
\end{aligned}
\]
A candidate pair $(P,S)$ of length $n$ has overlap of
length $n-\tau$. Put $h_n:=n-\tau-2$ and write this overlap
as $aub$, with $u\in\Sigma^{h_n}$ and $a,b\in\Sigma$. Then
\begin{equation}\label{eq:edge}
 P=aubB,\qquad S=Aaub,\qquad A,B\in\Sigma^\tau.
\end{equation}
Let
\[
 (Aa,u,bB)\sim\operatorname{Unif}
 (\Sigma^{\tau+1}\times\Sigma^{h_n}\times\Sigma^{\tau+1}).
\]
Set
\[
\begin{aligned}
 v&:=ubB,& l&:=|\mathcal L_{\mathcal T}(v)|,\\
 w&:=Aau,& r&:=|\mathcal R_{\mathcal T}(w)|.
\end{aligned}
\]
Both $v$ and $w$ are uniform on $\Sigma^{n-1}$ and share
$u$. Conditional on $u$, they are independent.
Define $F(\mathcal T)$ and $Z(\mathcal T)$ by \eqref{eq:theta}
with these $l,r$. The laws of $l$ and $r$ separately are unchanged at
greater lengths since $s_i\le n-1$.

For each $u\in\Sigma^{h_n}$, define a bipartite graph
$\mathcal G_u=(V_L,V_R,E_u)$ with vertex sets
\[
 V_L:=\{\mathrm L\}\times\Sigma^{\tau+1},\qquad
 V_R:=\{\mathrm R\}\times\Sigma^{\tau+1}.
\]
The tags $\mathrm L,\mathrm R$ specify the side. Thus
\[
 V_L\cap V_R=\varnothing,\qquad |V_L|=|V_R|=Q:=2^{\tau+1}.
\]
For $x=(\mathrm L,Aa)\in V_L$ and $y=(\mathrm R,bB)\in V_R$, define the color
$\chi$ and the set of accepted colors $\mathcal B_u$ by
\[
\begin{aligned}
 \chi(x)&:=a,& \mathcal B_u(x)&:=\mathcal R_{\mathcal T}(Aau),\\
 \chi(y)&:=b,& \mathcal B_u(y)&:=\mathcal L_{\mathcal T}(ubB).
\end{aligned}
\]
A vertex $z$ is \emph{free} iff $\mathcal B_u(z)=\Sigma$.
For $(x,y)\in V_L\times V_R$ put
\[
 (x,y)\in E_u
 \iff \chi(y)\in\mathcal B_u(x)
 \ \text{and}\ \chi(x)\in\mathcal B_u(y).
\]
For $e=((\mathrm L,Aa),(\mathrm R,bB))$ put
\[
 \Phi_u(e):=(aubB,Aaub).
\]
By \eqref{eq:edge}, $\Phi_u$ maps $E_u$ bijectively onto
the pairs with middle string $u$ that can individually
extend $\mathcal T$.

\begin{definition}
For $W\subseteq E_u$, let $N_W(z)$ denote the neighbors
of $z$ in $(V_L,V_R,W)$. Then
\[
\begin{aligned}
 W\text{ is a \emph{matching}}
 &\iff \max_z |N_W(z)|\le1,\\
 W\text{ is a \emph{selection}}
 &\iff \max_{z,c}|N_W(z)\cap\chi^{-1}(c)|\le1,
\end{aligned}
\]
where $z\in V_L\cup V_R$ and $c\in\Sigma$.
\end{definition}

For $e=(x,y)\in E_u$ define
\[
 t_u(e):=\mathbf 1_{\{\mathcal B_u(x)=\Sigma\}}
          +\mathbf 1_{\{\mathcal B_u(y)=\Sigma\}}.
\]
Let $\mathcal T'$ extend $\mathcal T$ by the pairs of
matchings $\mathcal M_u\subseteq E_u$ for all $u\in\Sigma^{h_n}$.
Then
\begin{equation}\label{eq:system-erasures}
 Z(\mathcal T')-Z(\mathcal T)
 =2^{1-n}\sum_u\sum_{e\in\mathcal M_u}(2-t_u(e)).
\end{equation}
Indeed, $S^-(S)=Aau$ and $P^-(P)=ubB$ each determine $u$
and the corresponding vertex. The erasures on each side
are therefore distinct across all chosen edges. For each
pair in \eqref{eq:edge},
\[
\begin{aligned}
 \mathcal L_{\mathcal T'}(ubB)&=\mathcal L_{\mathcal T}(ubB)\setminus\{a\},\\
 \mathcal R_{\mathcal T'}(Aau)&=\mathcal R_{\mathcal T}(Aau)\setminus\{b\}.
\end{aligned}
\]
Exactly $2-t_u(e)$ sets become empty per edge. Each argument
has probability $2^{1-n}$ under the uniform law on $\Sigma^{n-1}$.
To compute $Z(\mathcal T')$ at length $n+1$, append a bit to
$ubB$ or prepend one to $Aau$. The two extensions have the
same admissible bits and combined probability $2^{1-n}$.

Two edges give the same $S$ exactly when they share their
left vertex and their right vertices have the same color.
The analogous condition for $P$ interchanges left and right.
Thus a selection is precisely a set of edges giving distinct
$P$'s and distinct $S$'s. Each string determines $u$.

For $(a,b)\in\Sigma^2$ put
\[
\begin{aligned}
 V_L^{ab}(u)&:=\{x\in V_L:\chi(x)=a,\ b\in\mathcal B_u(x)\},\\
 V_R^{ab}(u)&:=\{y\in V_R:\chi(y)=b,\ a\in\mathcal B_u(y)\},\\
 L_{ab}(u)&:=|V_L^{ab}(u)|,\quad R_{ab}(u):=|V_R^{ab}(u)|.
\end{aligned}
\]
Put $E_u^{ab}:=V_L^{ab}(u)\times V_R^{ab}(u)$. Each edge $(x,y)$
belongs to exactly one such set, with $(a,b)=(\chi(x),\chi(y))$.
Writing $\bigsqcup$ for disjoint union, we have
\[
 E_u=\bigsqcup_{a,b\in\Sigma} E_u^{ab}.
\]
By the definition of a selection, $W$ is a selection if and only if $W\cap E_u^{ab}$ is a matching for all $a,b$.
Since each $E_u^{ab}$ is complete bipartite, $W\cap E_u^{ab}$ extends independently to size
$\min\{L_{ab}(u),R_{ab}(u)\}$. Thus every selection extends to
one of maximum size
\begin{equation}\label{eq:capacity}
 N_u(\mathcal T):=\max_{W\text{ a selection}}|W|
 =\sum_{a,b\in\Sigma}\min\{L_{ab}(u),R_{ab}(u)\}.
\end{equation}
Since distinct $u$ give disjoint sets of $P$'s and of $S$'s,
\[
 2^nG_n(\mathcal T)=\sum_{u\in\Sigma^{h_n}}N_u(\mathcal T).
\]

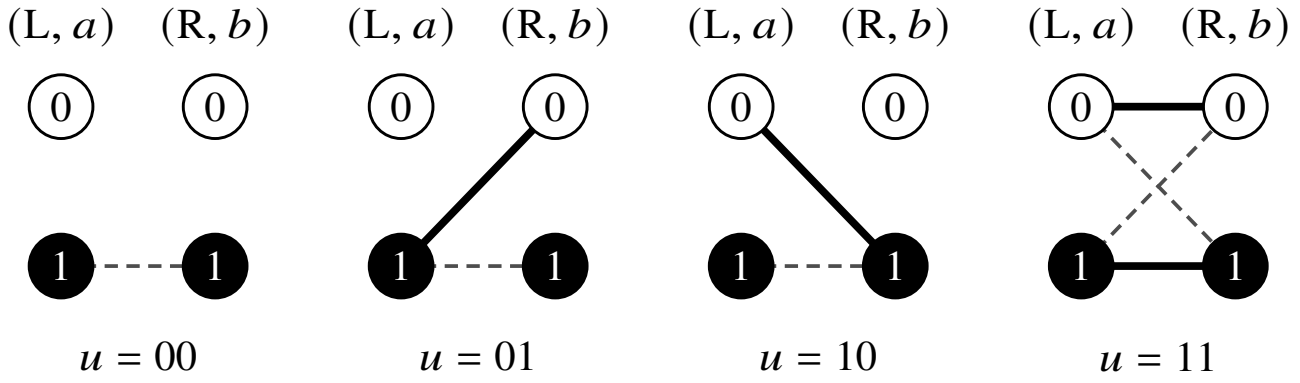
\begin{figure}[!ht]
\centering
\begin{tikzpicture}[x=1pt,y=1pt,font=\footnotesize,
  bit/.style={circle,draw=black,line width=.55pt,inner sep=0pt,
              minimum size=12pt,fill=white},
  other/.style={draw=black!70,line width=.7pt,dash pattern=on 2.5pt off 1.6pt},
  chosen/.style={draw=black,line width=1.45pt}]
  \foreach \u/\offset in {00/0,01/64,10/128,11/192}{
    \begin{scope}[xshift=\offset pt]
      \node at (0,15) {$(\mathrm L,a)$};
      \node at (29,15) {$(\mathrm R,b)$};
      \foreach \i in {0,1}{
        \coordinate (L\u\i) at (0,{-30*\i});
        \coordinate (R\u\i) at (29,{-30*\i});
      }
      \node at (14.5,-47) {$u=\u$};
    \end{scope}
  }
  \foreach \u/\a/\b in {00/1/1,01/1/1,10/1/1,11/0/1,11/1/0}
    \draw[other] (L\u\a) -- (R\u\b);
  \foreach \u/\a/\b in {01/1/0,10/0/1,11/0/0,11/1/1}
    \draw[chosen] (L\u\a) -- (R\u\b);
  \foreach \u in {00,01,10,11}{
    \foreach \side in {L,R}{
      \node[bit] at (\side\u0) {$0$};
      \node[bit,fill=black,text=white] at (\side\u1) {$1$};
    }
  }
\end{tikzpicture}
\caption{Bipartite graphs for $\mathcal C=\{00\}$, $\tau=0$ and $n=4$.
The edge joining $(\mathrm L,a)$ and $(\mathrm R,b)$ represents $aub$.
Solid edges form $\mathcal M_u$.
Dashed edges represent the other available words.}
\label{fig:four-graphs}
\end{figure}

\emph{Example.} Let $\tau=0$, $n=4$ and $\mathcal C:=\{00\}$.
Then $F(\mathcal C)=1$ and $Z(\mathcal C)=0$.
Identify $((\mathrm L,a),(\mathrm R,b))\in E_u$ with $aub$.
For each matching $\mathcal M_u$ in Fig.~\ref{fig:four-graphs},
put $\mathcal C'_u:=\mathcal C\cup \mathcal M_u$.
\[
\begin{array}{@{}c|l|l|c@{}}
 u&\text{Available words}&\mathcal M_u&Z(\mathcal C'_u)-Z(\mathcal C)\\ \hline
 00&1001&\varnothing&0\\
 01&1010,\ 1011&1010&1/8\\
 10&0101,\ 1101&0101&1/8\\
 11&0110,\ 0111,\ 1110,\ 1111&0110,\ 1111&0
\end{array}
\]

For $u=11$ all four edges form a selection but at most
two form a matching. The first bit is forced for $u=01$
and the last for $u=10$. Thus $\mathcal C':=\bigcup_u\mathcal C'_u$
has mass $1/2$ and $F(\mathcal C')=Z(\mathcal C')=1/4$.

\subsection{Swapping Colors}

Fix $u\in\Sigma^{h_n}$ and put $\bar c:=1-c$ for
$c\in\Sigma$. A \emph{left swap} exchanges the colors of
the left vertices while retaining their accepted colors.
A \emph{right swap} acts analogously on the right.

\begin{lemma}\statementlabel{lem:swaps}
For each $u$, either swap can be realized by a $\tau$-system
$\mathcal T'$ of the same lengths as $\mathcal T$. The new
counts in $\mathcal G_u$ satisfy
\[
 (L'_{ab}(u),R'_{ab}(u))=
 \begin{cases}
 (L_{\bar a b}(u),R_{ab}(u)),&\text{left swap},\\
 (L_{ab}(u),R_{a\bar b}(u)),&\text{right swap}.
 \end{cases}
\]
All other graphs are unchanged, and
\[
 F(\mathcal T')=F(\mathcal T),\qquad Z(\mathcal T')=Z(\mathcal T).
\]
\end{lemma}

\begin{IEEEproof}
Define $\sigma_u,\psi_u:\Sigma^*\to\Sigma^*$ by
\[
\begin{aligned}
 \sigma_u(z)&:=
 \begin{cases}
 v\bar a ub,&z=vaub,\\
 z,&\text{otherwise},
 \end{cases}\\
 \psi_u(z)&:=
 \begin{cases}
 au\bar b v,&z=aubv,\\
 z,&\text{otherwise},
 \end{cases}
\end{aligned}
\]
where $v\in\Sigma^*$ and $a,b\in\Sigma$. For $z,w\in\Sigma^*$,
\begin{equation}\label{eq:swap-relations}
\begin{aligned}
 z\in\Sigma^*w &\iff \sigma_u(z)\in\Sigma^*\sigma_u(w),\\
 z\in w\Sigma^* &\iff \psi_u(z)\in\psi_u(w)\Sigma^*.
\end{aligned}
\end{equation}
Indeed, put $d:=|u|+2=n-\tau$. If $z$ ends in $w$ and
$|w|<d$, then $\sigma_u$ fixes the last $|w|$ bits of $z$
and fixes $w$. If $|w|\ge d$, the last $d$ bits of $z$
and $w$ coincide, so $\sigma_u$ makes the same change in
both. The reverse implication follows from
$\sigma_u^2=\mathrm{id}$. The prefix equivalence follows
by the same argument on the first $d$ bits.

For each earlier pair set
\[
 (P'_i,S'_i):=
 \begin{cases}
 (P_i,\sigma_u(S_i)),&\text{left swap},\\
 (\psi_u(P_i),S_i),&\text{right swap}.
 \end{cases}
\]
Equation~\eqref{eq:swap-relations} preserves the two
exclusion conditions. The only bit that can change is
the $d$th from the left in $P_i$ or from the right in $S_i$.
Since $s_i<n$, the overlap length satisfies
\[
 |X_i|=\max\{s_i-\tau,0\}<n-\tau=d.
\]
Thus $X_i$ is unchanged and $\mathcal T':=(P'_i,S'_i)_i$
is a $\tau$-system.

Let $\mathcal B'_u$ denote the accepted colors for
$\mathcal T'$. For a left swap, $x=(\mathrm L,Aa)$ and
$x'=(\mathrm L,A\bar a)$ satisfy
\[
\begin{aligned}
 b\in\mathcal B_u(x)
 &\iff Aaub\notin\textstyle\bigcup_i\Sigma^*S_i\\
 &\iff A\bar a ub\notin\textstyle\bigcup_i\Sigma^*S'_i\\
 &\iff b\in\mathcal B'_u(x').
\end{aligned}
\]
Thus $\chi(x')=\overline{\chi(x)}$ and
$\mathcal B'_u(x')=\mathcal B_u(x)$. The right vertices
retain their accepted colors since $P'_i=P_i$.
Similarly, a right swap sends $y=(\mathrm R,bB)$ to
$y'=(\mathrm R,\bar b B)$ with
$\mathcal B'_u(y')=\mathcal B_u(y)$. This gives the stated
counts.

For $u'\ne u$ of the same length, $\sigma_u$ fixes
$Aau'b$ and $\psi_u$ fixes $au'bB$. Thus the swaps act
independently for each $u$. They permute the accepted
color sets on each side, preserving the numbers of free
and closed ends by \eqref{eq:theta}.
\end{IEEEproof}

\emph{Example.} Let $\tau=1$, $n=3$, $u=\varepsilon$ and
$\mathcal T:=\{(01,00)\}$. The left swap gives
$\mathcal T'=\{(01,10)\}$. The vertex of color $0$ labeled
$(\mathrm L,00)$ becomes $(\mathrm L,01)$ of color $1$, with
\[
 \mathcal B_u((\mathrm L,00))
 =\mathcal B'_u((\mathrm L,01))=\{1\}.
\]

\subsection{A Matching Inside a Large Selection}

For each $u$, put
\[
\begin{aligned}
 f_u&:=|\{x\in V_L:\mathcal B_u(x)=\Sigma\}|,\\
 g_u&:=|\{y\in V_R:\mathcal B_u(y)=\Sigma\}|.
\end{aligned}
\]
The mean numbers of accepted colors satisfy
\begin{equation}\label{eq:sigma}
\begin{aligned}
 \lambda_L(u)&:=Q^{-1}\sum_{a,b}L_{ab}(u)\le1+f_u/Q,\\
 \lambda_R(u)&:=Q^{-1}\sum_{a,b}R_{ab}(u)\le1+g_u/Q,
\end{aligned}
\end{equation}
since only free vertices accept two colors.

\begin{lemma}\statementlabel{lem:local}
There are swaps from Lemma~\ref{lem:swaps} yielding a system
$\widehat{\mathcal T}$ in which each graph has a matching
$\mathcal M_u$ of size $M_u:=|\mathcal M_u|$ with
\begin{equation}\label{eq:localbounds}
\begin{aligned}
 M_u&\ge Q(\lambda_L(u)+\lambda_R(u)-2)/2,\\
 N_u(\widehat{\mathcal T})&\ge Q\lambda_L(u)\lambda_R(u)/2.
\end{aligned}
\end{equation}
Exactly $\min\{f_u,g_u\}$ matched edges have two free
endpoints. Each remaining matched edge has one.
\end{lemma}

\begin{IEEEproof}
If $f_u<g_u$, transpose the graph by $(x,y)\mapsto(y,x)$.
For $a,b\in\Sigma$ this interchanges
\begin{equation}\label{eq:transpose}
\begin{aligned}
 f_u&\leftrightarrow g_u,& \lambda_L(u)&\leftrightarrow\lambda_R(u),\\
 V_L^{ab}(u)&\leftrightarrow V_R^{ba}(u),&
 L_{ab}(u)&\leftrightarrow R_{ba}(u).
\end{aligned}
\end{equation}
In this orientation $f_u\ge g_u$. For $a\in\Sigma$ put
\[
 L_a(u):=\sum_b L_{ab}(u),\qquad
 R_a(u):=\sum_b R_{ab}(u).
\]
Choose $a\in\arg\max_{c\in\Sigma}R_c(u)$. Swap left
colors iff $L_a(u)<L_{\bar a}(u)$. Denote counts after
this choice and either right swap by primes. Then
\[
\begin{aligned}
 L'_a(u)&=\max_c L_c(u)\ge Q\lambda_L(u)/2,\\
 R'_c(u)&=R_c(u)\quad(c\in\Sigma),\qquad
 R_a(u)\ge Q\lambda_R(u)/2.
\end{aligned}
\]

Let $f'_{u,a}$ count free left vertices of color $a$.
Since $Q/2$ left vertices have this color,
$f'_{u,a}\ge L'_a(u)-Q/2$. Exactly $R_a(u)-g_u$
right vertices accept only $a$. First match
\begin{equation}\label{eq:single-free}
 k_u:=\min\{f'_{u,a},R_a(u)-g_u,f_u-g_u\}
\end{equation}
vertices from each of these two groups. Since $f_u-k_u\ge g_u$,
match all $g_u$ free right vertices to distinct remaining
free left vertices. Thus
\[
\begin{aligned}
 M_u&=g_u+k_u\\
 &\ge\min\{f_u,\ g_u+L'_a(u)-Q/2,\ R_a(u)\}.
\end{aligned}
\]
Put $D:=Q(\lambda_L(u)+\lambda_R(u)-2)/2$. By \eqref{eq:sigma},
\[
\begin{aligned}
 D&\le(f_u+g_u)/2\le f_u,\\
 D&\le L'_a(u)-Q/2+g_u/2,\\
 D&\le Q\lambda_R(u)/2\le R_a(u) \qquad(\lambda_L(u)\le2).
\end{aligned}
\]

Let $\mathcal T'$ result from the chosen left swap and a
uniform choice between the identity and the right flip.
Then $L'_{cb}(u)$ is fixed and
$\mathbb E[R'_{cb}(u)]=R_c(u)/2$. Both counts lie in
$[0,Q/2]$, where $\min\{x,y\}\ge 2xy/Q$. Thus
\eqref{eq:capacity} gives
\[
\begin{aligned}
 \mathbb E[N_u(\mathcal T')]
 &\ge \tfrac2Q\sum_{c,b} L'_{cb}(u)\mathbb E[R'_{cb}(u)]\\
 &=\tfrac1Q\sum_c L'_c(u)R_c(u)\\
 &\ge\tfrac1{2Q}\Bigl(\sum_c L'_c(u)\Bigr)\Bigl(\sum_c R_c(u)\Bigr)\\
 &=Q\lambda_L(u)\lambda_R(u)/2.
\end{aligned}
\]
The last inequality follows from
$(L'_0(u)-L'_1(u))(R_0(u)-R_1(u))\ge0$. Take the better
right swap and restore the original orientation. By
Lemma~\ref{lem:swaps} these choices for distinct $u$ combine
into a single system $\widehat{\mathcal T}$.
\end{IEEEproof}

Let $\widehat{\mathcal T}$ be as in Lemma~\ref{lem:local}.
For each $u$ choose a maximum selection $\mathcal W_u$
containing $\mathcal M_u$ in the resulting graph. Then
\[
 |\mathcal W_u|=N_u(\widehat{\mathcal T}).
\]
The swaps preserve $f_u,g_u,\lambda_L(u),\lambda_R(u)$,
but $N_u(\widehat{\mathcal T})$ may differ from $N_u(\mathcal T)$.

Under the joint law of $(Aa,u,bB)$ above, $l$ and $r$
are conditionally independent given $u$. Thus
\[
\begin{aligned}
 \mathbb E[r\mid u]&=\lambda_L(u),\qquad \mathbb E[l\mid u]=\lambda_R(u),\\
 \mathbb E[lr\mid u]&=\mathbb E[l\mid u]\mathbb E[r\mid u]=\lambda_R(u)\lambda_L(u).
\end{aligned}
\]
The sets $P_i\Sigma^{n-s_i}$ are pairwise disjoint, as are
the sets $\Sigma^{n-s_i}S_i$. Each union has size $2^n\mu$.
Counting admissible bits over the uniform erasures gives
\begin{equation}\label{eq:averages}
 \mathbb E[l]=\mathbb E[r]=2(1-\mu).
\end{equation}
Since $j-1=\mathbf 1_{\{j=2\}}-\mathbf 1_{\{j=0\}}$
for $j\in\{0,1,2\}$,
\begin{equation}\label{eq:system-balance}
 F(\mathcal T)-Z(\mathcal T)=\mathbb E[l+r-2]=2-4\mu.
\end{equation}
Using
$Q\,2^{h_n}=2^{n-1}$ in \eqref{eq:localbounds} gives
\begin{equation}\label{eq:matched}
 2^{-n}\sum_u M_u\ge\tfrac14(\mathbb E[l+r]-2)=\tfrac12-\mu.
\end{equation}
Every matched edge has a free endpoint. By
\eqref{eq:capacity}, the maximum mass available after the
swaps satisfies
\begin{equation}\label{eq:unmatched}
\begin{aligned}
 G_n(\widehat{\mathcal T})&=2^{-n}\sum_u|\mathcal W_u|
 \ge\tfrac14\mathbb E[lr]\\
 &\ge\tfrac34-\mu-\tfrac14\min\{F(\mathcal T),Z(\mathcal T)\}.
\end{aligned}
\end{equation}
The last inequality uses the expansion of $lr$ in
\eqref{eq:identity} and the event bound in \eqref{eq:room}.

\section{Proof of the Kraft Bound}\label{sec:induction}

\begin{IEEEproof}[Proof of Theorem~\ref{th:aux}]
We proceed by induction on $L$ simultaneously for all $\tau\ge0$.
For $L=0$, \eqref{eq:ceiling} permits only the list $(0)$.
Take $(P,S)=(\varepsilon,\varepsilon)$.

Let $L>0$. Since $K\le1$, all lengths are positive.
Relabel the indices so that $1\le s_1\le\cdots\le s_m=L$.
Let $\mathcal T$ be the current $\tau$-system. Put
\[
 K_{\le t}:=\sum_{i:s_i\le t}2^{-s_i},\qquad \mu_0:=K_{\le \tau+1}.
\]

\emph{Case 1. $K\le1/2$ or $\mu_0\ge1/3$.}
For each $i$ with $s_i\le\tau+1$ let
\[
 \delta_i:=\sum_{j<i}2^{-s_j},\qquad
 I_i:=[\delta_i,\delta_i+2^{-s_i}).
\]
Since $2^{s_i}\delta_i$ is integral, $I_i$ is the dyadic interval
of an $s_i$-bit word $P_i$. Take $S_i$ to be its reversal.
Disjointness gives prefix-freeness and reversal gives
suffix-freeness. If $s_i=\tau+1$, the first bit of $P_i$
equals the last bit of $S_i$. Otherwise $X_i=\varepsilon$.

The intervals partition $[0,\mu_0)$ and none straddles
$1/2$. Thus
\[
\begin{aligned}
 \mu_0\le1/2&\implies P_i\in0\Sigma^*,\ S_i\in\Sigma^*0
               \implies Z(\mathcal T)=0,\\
 \mu_0\ge1/2&\implies [0,1/2)\subseteq\bigcup_i I_i
               \implies F(\mathcal T)=0.
\end{aligned}
\]
In the first case bit $1$ remains admissible at either end.
In the second, bit $0$ is excluded at both ends of every
longer candidate.

\emph{Case 2. $K>1/2$ and $\mu_0<1/3$.}
Take the
first $k$ entries as in Section~\ref{sec:shortening}, of mass
$\beta$ given by \eqref{eq:beta}. Since $\mu_0<1/3$,
$J=s_k\ge\tau+2$. The shortened list satisfies
\eqref{eq:ceiling} with equality at maximum length $J-1<L$.
Induction gives a $(\tau+1)$-system for these shortened
lengths. Lemma~\ref{lem:lift} restores a $\tau$-system for
the first $k$ entries.

Let $\mathcal T$ consist of the pairs below $J$ and put
$\mu:=K(\mathcal T)=K_{\le J-1}$. Among all $k$ restored
pairs, the $P'_i=P^-(P_i)$ are prefix-free and the
$S'_i=S^-(S_i)$ are suffix-free.
Thus each $v\in\Sigma^{J-1}$ has at most one $P'_i$ as a
prefix and at most one $S'_i$ as a suffix. Hence
\[
 |\mathcal L_{\mathcal T}(v)|\ge1,\qquad
 |\mathcal R_{\mathcal T}(v)|\ge1,\qquad Z(\mathcal T)=0.
\]
For each restored pair of length $J$, neither erasure
conflicts with a shorter erasure. Therefore
\[
 \mathcal L_{\mathcal T}(P'_i)=\mathcal R_{\mathcal T}(S'_i)=\Sigma
 \qquad(s_i=J,\ i\le k).
\]
These pairs have distinct erasures on each side and give
matching edges with two free endpoints. Consequently
\begin{equation}\label{eq:restored}
 \sum_u\min\{f_u,g_u\}\ge2^J(\beta-\mu).
\end{equation}

\emph{Extension.} For $K>1/2$ we maintain the following
bounds at mass $z:=K(\mathcal T)$.
\begin{equation}\label{eq:invariant}
\begin{aligned}
 z\le1/2&\implies Z(\mathcal T)\le2\max\{0,z-1/3\},\\
 z\ge1/2&\implies F(\mathcal T)\le1/3.
\end{aligned}
\end{equation}
Both initial systems satisfy \eqref{eq:invariant}. At $z=1/2$
we have $F(\mathcal T)=Z(\mathcal T)$ by \eqref{eq:system-balance}.

Process the remaining lengths $n\ge\tau+2$ in increasing
order. Put
\[
 \mu:=K_{\le n-1},\qquad d:=2^n(K_{\le n}-\mu).
\]
By Lemmas~\ref{lem:swaps} and~\ref{lem:local}, the system
$\widehat{\mathcal T}$ after the swaps satisfies
\[
 F(\widehat{\mathcal T})=F(\mathcal T),\qquad
 Z(\widehat{\mathcal T})=Z(\mathcal T).
\]
If $K\le1/2$, then \eqref{eq:matched} gives
\[
 2^{-n}\sum_u M_u\ge1/2-\mu\ge K-\mu\ge d2^{-n}.
\]
Any $d$ of these matching edges suffice at each length.

Suppose $K>1/2$. At $z=\mu$, \eqref{eq:invariant} gives
$\min\{F(\mathcal T),Z(\mathcal T)\}\le1/3$. Hence
\[
 G_n(\widehat{\mathcal T})\ge\tfrac23-\mu
 \quad\Longrightarrow\quad
 2^nG_n(\widehat{\mathcal T})\ge d
\]
by \eqref{eq:unmatched} and \eqref{eq:roundcapacity}.
By \eqref{eq:matched} we may first take
\[
 t:=\min\{d,\,2^n\max\{0,1/2-\mu\}\}
\]
matching edges, giving priority to those with two free
endpoints. By \eqref{eq:capacity} these extend to a selection
of $d$ edges across the graphs.

Order these $d$ edges with the $t$ matched edges first,
retaining their priority order.
Let $\mathcal T_j$ extend $\widehat{\mathcal T}$ by the
first $j$ edges, $0\le j\le d$, and put $z_j:=\mu+j2^{-n}$.
In Case 2 at $n=J$, $\beta\le\min\{1/2,\mu+d2^{-J}\}$.
By \eqref{eq:restored} and Lemma~\ref{lem:local}, the first
$2^J(\beta-\mu)\le t$ edges have two free endpoints, so
$Z(\mathcal T_j)=0$ for $z_j\le\beta$.
In Case 1 with $\mu_0\le1/2$ we start at $\mu_0\ge1/3$
with $Z(\mathcal T)=0$. For $1\le j\le t$,
\[
 Z(\mathcal T_j)-Z(\mathcal T_{j-1})
 \le 2^{1-n}=2(z_j-z_{j-1})
\]
by \eqref{eq:system-erasures} applied to the two initial
segments of the matching. This preserves the first bound
in \eqref{eq:invariant} up to mass $1/2$.

If $\mu\le1/2\le z_d$, then $z_t=1/2$ and
\eqref{eq:system-balance} gives
$F(\mathcal T_t)=Z(\mathcal T_t)\le1/3$.
For $\mu>1/2$ the second bound already holds at $t=0$.
Further insertions only remove admissible bits, so
$F(\mathcal T_d)\le F(\mathcal T_t)$. This proves
\eqref{eq:invariant} for the next system and completes
the induction.
\end{IEEEproof}

\begin{IEEEproof}[Proof of Theorem~\ref{th:main}]
Let $s_1,\ldots,s_m$ list the prescribed lengths, each $s$
occurring $n_s$ times. For $m>0$, $K(\boldsymbol n)\le2/3$
implies \eqref{eq:ceiling}. Set $\tau=0$ in Theorem~\ref{th:aux}.
Then $P_i=S_i$ for every $i$, so $\{P_i\}_{i=1}^m$ is
fix-free. The empty list gives the empty code.
\end{IEEEproof}

\emph{Example.} For $(n_2,n_4,n_5)=(1,4,5)$ we have
$J=4$, $\beta=3/8$. The shortened list $(1,3,3)$ gives
the pairs in Section~\ref{sec:pairs}. By \eqref{eq:lift}
and the matching in Section~\ref{sec:local},
\[
\begin{aligned}
 \mathcal C&:=\{00,0110,1111\}\cup\{1010,0101\},\\
 (\mu,F(\mathcal C),Z(\mathcal C))&=(1/2,1/4,1/4).
\end{aligned}
\]
Equation~\eqref{eq:room} gives $|\mathcal A_5(\mathcal C)|\ge6$. Directly,
\[
 \mathcal A_5(\mathcal C)=\left\{\begin{array}{ccc}
 01001,&01110,&10001,\\
 10010,&10011,&10111,\\
 11001,&11011,&11101
 \end{array}\right\}.
\]
Any five words of $\mathcal A_5(\mathcal C)$ complete the code.

\subsection{Countably Infinite Lists}

\begin{corollary}\statementlabel{cor:infinite}
Let $(s_i)_{i\ge1}$ be a sequence of positive integers with
$\sum_{i\ge1}2^{-s_i}\le2/3$. There exist pairwise distinct
words $x_i\in\Sigma^{s_i}$ such that
$\mathcal C=\{x_i:i\ge1\}$ is fix-free.
\end{corollary}

\begin{IEEEproof}
For $j\ge0$, let $\mathcal X_j$ consist of all tuples
$(x_i)_{i=1}^j\in\prod_{i=1}^j\Sigma^{s_i}$ satisfying
\[
 x_k\notin x_i\Sigma^*\cup\Sigma^*x_i
 \qquad(1\le i,k\le j,\ i\ne k).
\]
The root is $()\in\mathcal X_0$. For $v\in\mathcal X_j$
the children are the tuples $(v,x)\in\mathcal X_{j+1}$
with $x\in\Sigma^{s_{j+1}}$, at most $2^{s_{j+1}}$ in number.
Since $\sum_{i=1}^j2^{-s_i}\le2/3$, Theorem~\ref{th:main}
gives $\mathcal X_j\ne\varnothing$. By K\H{o}nig's infinity
lemma there is a path $(v_j)_{j\ge0}$ with
$v_j=(x_1,\ldots,x_j)\in\mathcal X_j$ for all $j$.
Taking $j=\max\{i,k\}$ excludes equality and both prefix
and suffix conflicts for every $i\ne k$.
\end{IEEEproof}

\section{Construction Algorithm}\label{sec:algorithm}

\begin{corollary}\statementlabel{cor:algorithm}
Given the nonzero multiplicities $(s,n_s)$ of a finitely
supported $\boldsymbol n$ with $K(\boldsymbol n)\le2/3$, put
$m:=\sum_s n_s$. A deterministic algorithm constructs a
compact representation of a binary fix-free code realizing
$\boldsymbol n$ in $\mathcal O(m\log^2 m)$ time on a word
RAM with $\Theta(\log(m+s_{\max}+2))$-bit words, where
$s_{\max}:=\max(\{s:n_s>0\}\cup\{0\})$.
\end{corollary}

\subsection{Reduction to Short Lengths}

Return $\varnothing$ if $m=0$. Otherwise put
\[
 k_0:=\lceil\log_2(3m)\rceil,\qquad
 m_{\mathrm{long}}:=\sum_{s\ge2k_0}n_s,\qquad 3m\le2^{k_0}<6m.
\]
Let $\boldsymbol s$ list the $m-m_{\mathrm{long}}$ lengths below $2k_0$ and
$\ell_1,\ldots,\ell_{m_{\mathrm{long}}}$ the remaining lengths, with repetitions.
We construct the code in three steps.
\begin{enumerate}
\item Compute $\mathcal T:=\operatorname{Build}(0,\boldsymbol s)$
as defined in Section~\ref{sec:build}. Since $\tau=0$,
$P_i=S_i$ and $\mathcal D:=\{P_i:(P_i,S_i)\in\mathcal T\}$
is fix-free.
\item In two tables indexed by $\Sigma^{k_0}$, mark for each
$x\in\mathcal D$ the sets
\[
\begin{aligned}
 U_x&:=\{v\in\Sigma^{k_0}:v\in x\Sigma^*\ \text{or}\ x\in v\Sigma^*\},\\
 V_x&:=\{v\in\Sigma^{k_0}:v\in\Sigma^*x\ \text{or}\ x\in\Sigma^*v\}.
\end{aligned}
\]
Let $v_i^P,v_i^S$ be the $i$th unmarked entries of the
respective tables in lexicographic order.
\item Return the short words in $\mathcal D$ and the triples
\[
 (v_i^P,\ell_i-2k_0,v_i^S),\qquad 1\le i\le m_{\mathrm{long}},
\]
where $(v,r,w)$ represents the word $v0^rw$.
\end{enumerate}

For either table the number of marking operations is
\begin{equation}\label{eq:markcost}
\begin{aligned}
 \sum_{x\in\mathcal D}2^{\max\{k_0-|x|,0\}}
 &\le 2^{k_0}K(\mathcal D)+m-m_{\mathrm{long}}\\
 &\le \tfrac23\,2^{k_0}+m-m_{\mathrm{long}}\le 2^{k_0}-m_{\mathrm{long}}.
\end{aligned}
\end{equation}
Thus both tables supply $m_{\mathrm{long}}$ entries. A prefix conflict
with $x\in\mathcal D$ would imply $v_i^P\in U_x$, and a
suffix conflict would imply $v_i^S\in V_x$. Among the
long words, both the $k_0$-bit prefixes and the $k_0$-bit
suffixes are pairwise distinct.

\subsection{Construction of the Short Pairs}\label{sec:build}

Fix an integer $\tau\ge0$. Let $\boldsymbol s=(s_i)_{i=1}^h$
be a list of nonnegative integers, either empty or satisfying
\eqref{eq:ceiling}. Define the $\tau$-system
\[
 \operatorname{Build}(\tau,\boldsymbol s):=((P_i,S_i))_{i=1}^h,
 \qquad |P_i|=|S_i|=s_i,
\]
recursively, with base cases
\[
\begin{aligned}
 \operatorname{Build}(\tau,())&=(),\\
 \operatorname{Build}(\tau,(0))&=((\varepsilon,\varepsilon)).
\end{aligned}
\]

\emph{1) Length multiplicities.} Otherwise $L:=\max_i s_i\ge1$
and $\min_i s_i\ge1$.
For $1\le n\le L$ let $\mathcal I_n$ be the increasing list
of indices $i\le h$ with $s_i=n$. Put
\[
 d_n:=|\mathcal I_n|,\qquad K_{\le t}:=\sum_{1\le n\le\min\{t,L\}}d_n2^{-n}.
\]
Put $K:=K_{\le L}$ and $\mu_0:=K_{\le\tau+1}$.

\emph{2) Initial system.} Let $\mathcal T_{<n}$ denote the
pairs assigned to indices with $s_i<n$. Define $n_0$ and
$\mathcal T_{<n_0}$ by the following two cases.

\emph{Case $K\le1/2$ or $\mu_0\ge1/3$.}
Set $n_0:=\min\{\tau+2,L+1\}$. For the $j$th index
$i$ in $\mathcal I_n$, $n<n_0$, put
\[
\begin{aligned}
 \delta_i&:=K_{\le n-1}+(j-1)2^{-n},\\
 P_i&:=\operatorname{bin}_n(2^n\delta_i),\qquad S_i:=P_i^{\mathrm{rev}},
\end{aligned}
\]
where $\operatorname{bin}_n$ is the $n$-bit binary representation
with leading zeros. These are the canonical intervals
$[\delta_i,\delta_i+2^{-n})$ of Section~\ref{sec:induction}.

\emph{Case $K>1/2$ and $\mu_0<1/3$.} Put
\[
\begin{aligned}
 J&:=\min\{n:K_{\le n}\ge1/3\},\qquad n_0:=J,\\
 q_J&:=\lceil 2^J/3\rceil-2^JK_{\le J-1}.
\end{aligned}
\]
Since $K_{\le J-1}<1/3\le K_{\le J}$, we have
$1\le q_J\le d_J$. Let $\mathcal I$ be the concatenation of
$\mathcal I_1,\ldots,\mathcal I_{J-1}$ and the first $q_J$
indices of $\mathcal I_J$. Its prescribed mass is
\[
 \beta:=\sum_{i\in\mathcal I}2^{-s_i}
 =K_{\le J-1}+q_J2^{-J}=2^{-J}\lceil2^J/3\rceil.
\]
Define $\operatorname{Lift}_\tau$ by \eqref{eq:lift}, applied
to each pair. The recursion is
\[
\begin{aligned}
 \mathcal T'&:=\operatorname{Build}
   \bigl(\tau+1,(s_i-1)_{i\in\mathcal I}\bigr),\\
 \mathcal T_{<J}&:=\left.\operatorname{Lift}_\tau(\mathcal T')
                     \right|_{\{i:s_i<J\}} .
\end{aligned}
\]
Index $\mathcal T'$ by $\mathcal I$ in the order of the call.
The recursive call has maximum length $J-1<L$
and mass $2\beta$, exactly the bound in \eqref{eq:ceiling}.

\emph{3) Extension.} For $n=n_0,\ldots,L$, put
$h_n:=n-\tau-2$. Set
$\mathcal T_{<n+1}:=\mathcal T_{<n}$ if $d_n=0$. Otherwise let
$\widehat{\mathcal T}_{<n}$ denote the result of the swaps
of Lemma~\ref{lem:local} on $\mathcal T_{<n}$. In each
resulting graph take the matching $\mathcal M_u$ and its
extension $\mathcal W_u$ from \eqref{eq:capacity}, with
\[
 \mathcal M_u\subseteq\mathcal W_u,\qquad
 |\mathcal M_u|=M_u,\qquad |\mathcal W_u|=N_u(\widehat{\mathcal T}_{<n}).
\]
Let $\widehat{\mathcal B}_u$ denote the accepted colors for
$\widehat{\mathcal T}_{<n}$. For $e=(x,y)\in\mathcal W_u$ put
\[
 \widehat t_u(e):=\mathbf 1_{\{\widehat{\mathcal B}_u(x)=\Sigma\}}
          +\mathbf 1_{\{\widehat{\mathcal B}_u(y)=\Sigma\}}.
\]
For $j\in\{1,2\}$ put
$\mathcal M_u^{(j)}:=\{e\in\mathcal M_u:\widehat t_u(e)=j\}$.
Define the priority of $e$ by
\[
 \eta_u(e):=
 \begin{cases}
 \widehat t_u(e),&e\in\mathcal M_u,\\
 0,&e\in\mathcal W_u\setminus\mathcal M_u.
 \end{cases}
\]
Take the first $d_n$ entries $(u_j,e_j)$ of
$\{(u,e):u\in\Sigma^{h_n},\ e\in\mathcal W_u\}$ in decreasing order of
$\eta_u(e)$, with ties resolved as in Section~\ref{sec:implicit}.
For $\mathcal I_n=(i_1,\ldots,i_{d_n})$,
define $\mathcal T_{<n+1}$ by
\[
 (P_i,S_i):=
 \begin{cases}
 (\widehat P_i,\widehat S_i),&s_i<n,\\
 \Phi_{u_j}(e_j),&i=i_j,\quad 1\le j\le d_n,
 \end{cases}
\]
where $\widehat{\mathcal T}_{<n}=((\widehat P_i,\widehat S_i))_{s_i<n}$.
Return $\operatorname{Build}(\tau,\boldsymbol s)=\mathcal T_{<L+1}$.

\emph{Correctness.} The initial systems are those of
Section~\ref{sec:induction}. Fix $n$ with $d_n>0$ in the
extension step and put $\mu:=K_{\le n-1}$. By \eqref{eq:matched},
\[
 \sum_u M_u\ge t:=\min\{d_n,2^n\max\{0,1/2-\mu\}\}.
\]
If $K\le1/2$, then $t=d_n$. Otherwise the invariant
\eqref{eq:invariant} at mass $\mu$, together with
\eqref{eq:unmatched} and \eqref{eq:roundcapacity}, gives
\[
 \sum_u N_u(\widehat{\mathcal T}_{<n})=2^nG_n(\widehat{\mathcal T}_{<n})
 \ge 2^n(K-\mu)\ge d_n.
\]
Thus in either case the first $d_n$ entries exist. They
give a selection in each graph, with matching edges in
the first $t$ positions. In the recursive case at $n=J$,
\eqref{eq:restored} and Lemma~\ref{lem:local} give
\[
 \sum_u|\mathcal M_u^{(2)}|
 =\sum_u\min\{f_u,g_u\}\ge q_J.
\]
The first $q_J$ edges therefore have priority two. This
is the order used to preserve \eqref{eq:invariant} in
Section~\ref{sec:induction} whenever $K>1/2$.

\subsection{Intersection Under Bit Reversal}\label{sec:reversal}

For $k\ge0$ identify $\Sigma^k$ with the integers in
$[0,2^k)$ via $\operatorname{bin}_k$, with
$\operatorname{bin}_0(0):=\varepsilon$. Define
\[
 \operatorname{rev}_k(x):=\operatorname{bin}_k^{-1}
 \bigl(\operatorname{bin}_k(x)^{\mathrm{rev}}\bigr).
\]
In Sections~\ref{sec:reversal} and~\ref{sec:implicit},
$[s,t)$ denotes $\{s,s+1,\ldots,t-1\}$.

\begin{lemma}\statementlabel{lem:reversal}
Let $m\ge1$ and $0\le b<2k_0$ be integers. Let $U,V\subseteq[0,2^{b})$
each be given by $\mathcal O(m)$ disjoint intervals.
For an integer $d\ge0$, put
\[
 D:=\{x\in U:\operatorname{rev}_{b}(x)\in V\}.
\]
One can report $\min\{d,|D|\}$ distinct elements of $D$
deterministically in $\mathcal O(m(b+1)+d)$ time.
\end{lemma}

\begin{IEEEproof}
For $d=0$ return $\varnothing$. Otherwise tabulate reversals of all strings of length at most $k_0$
using $(xc)^{\mathrm{rev}}=c\,x^{\mathrm{rev}}$ for $c\in\Sigma$. This costs
$\mathcal O(2^{k_0})=\mathcal O(m)$. Splitting a string into
two such parts gives constant-time reversal.

Decompose each interval of $U$ into maximal dyadic intervals
\[
 \mathcal D_{k,c}:=[c2^{b-k},(c+1)2^{b-k}),\quad 0\le k\le b,\quad 0\le c<2^k.
\]
Bisect $[0,2^{b})$ separately for each input interval,
stopping on containment or disjointness. At each depth only
the two boundary intervals can require further bisection.
Thus each depth contributes $\mathcal O(m)$ intervals.

Process $k=0,\ldots,b$ in order. Put $B:=2^k$ and
$y:=\operatorname{rev}_{b}(x)$.
The first $k$ bits of $x$ give
\[
 x\in \mathcal D_{k,c}\iff y\equiv\operatorname{rev}_k(c)\pmod B.
\]
For each nonempty interval $[s,t)$ of $V$ form
\[
 A_{s,t}:=\{y\bmod B:s\le y<t\}.
\]
This is $[0,B)$ if $t-s\ge B$ and otherwise a union of
at most two disjoint nonempty intervals. Sweep their endpoints and the queries
$r=\operatorname{rev}_k(c)$ in increasing order, processing
right endpoints, left endpoints and queries in that order
at ties. Break remaining ties by increasing $s$.
Maintain the intervals $[s,t)$ with $r\in A_{s,t}$
in a doubly linked list, appending new entries at the tail.

At a query $r$, each listed interval $[s,t)$ contributes
\[
 y=y_0+jB<t,\qquad y_0:=s+((r-s)\bmod B),\quad j\in\mathbb Z_{\ge0}.
\]
Output $\operatorname{rev}_{b}(y)$ for these $y$, stopping
after $d$ outputs. Each visited interval contributes at
least one output. Disjointness on both sides precludes
duplicates. The $\mathcal O(m)$ events per depth have
$\mathcal O(\log(m+1))$-bit keys. Radix sorting in base
$2^{k_0}$ takes a constant number of $\mathcal O(m)$-time
passes per depth.
\end{IEEEproof}

\emph{Example.} For $b=5$, $U=[8,16)$ and $V=[5,14)$,
\[
 x\in U\iff x\in 01\Sigma^3
 \iff \operatorname{rev}_5(x)\equiv 2\pmod4.
\]
The query returns $y\in\{6,10\}$, hence $D=\{12,10\}$.

\subsection{Implicit Representation of the Graphs}\label{sec:implicit}

\begin{lemma}\statementlabel{lem:implicit}
For $\tau+2\le n<2k_0$ with $d_n>0$, the extension
in Section~\ref{sec:build} on a list of at most $m$ entries takes $\mathcal O(m\log(m+1))$
time using at most $2m+16d_n$ graphs.
\end{lemma}

\begin{IEEEproof}
Put
$h_n:=n-\tau-2$ and $\mathcal T:=\mathcal T_{<n}$.
Define the exceptional middle strings by
\[
\begin{aligned}
 \mathcal E_P&:=\{u\in\Sigma^{h_n}:\exists i,\ P_i\in\Sigma u\Sigma^+\},\\
 \mathcal E_S&:=\{u\in\Sigma^{h_n}:\exists i,\ S_i\in\Sigma^+u\Sigma\},\\
 \mathcal E&:=\mathcal E_P\cup\mathcal E_S.
\end{aligned}
\]
Each earlier pair contributes at most one string per side,
so $|\mathcal E|\le2m$. Only swaps indexed by $\mathcal E$
can change an earlier pair.

For $u\in\Sigma^{h_n}$ put
\[
\begin{aligned}
 \mathcal X(u)&:=\{a\in\Sigma:au\notin\textstyle\bigcup_i P_i\Sigma^*\},\\
 \mathcal Y(u)&:=\{b\in\Sigma:ub\notin\textstyle\bigcup_i\Sigma^*S_i\}.
\end{aligned}
\]
For $u\notin\mathcal E$, every exclusion in \eqref{eq:edge}
comes from a pair of length at most $h_n+1$. Hence
\[
 \mathcal B_u((\mathrm L,Aa))=\mathcal Y(u),\qquad
 \mathcal B_u((\mathrm R,bB))=\mathcal X(u).
\]
Call $(\mathcal X(u),\mathcal Y(u))$ the \emph{type} of $u\notin\mathcal E$.
It determines the entire graph.

For $X,Y\subseteq\Sigma$, let
\[
\begin{aligned}
 \mathcal U_X&:=\{u\in\Sigma^{h_n}\setminus\mathcal E:\mathcal X(u)=X\},\\
 \mathcal V_Y&:=\{u^{\mathrm{rev}}:u\in\Sigma^{h_n},\ \mathcal Y(u)=Y\}.
\end{aligned}
\]
If $P_i=av$ with $|v|\le h_n$, then $a$ is excluded on
$v\Sigma^{h_n-|v|}$. If $S_i=wb$ with $|w|\le h_n$, then
$b$ is excluded on $w^{\mathrm{rev}}\Sigma^{h_n-|w|}$ in
reversed order. Each set is a dyadic interval.
Sorting these endpoints and removing the singletons in
$\mathcal E$ on the first side gives $\mathcal O(m)$
intervals in total.

For each $X,Y\subseteq\Sigma$, Lemma~\ref{lem:reversal}
with $b=h_n$ and $d=d_n$ reports a set $\mathcal U_{X,Y}$ satisfying
\[
\begin{aligned}
 \mathcal U_{X,Y}&\subseteq\mathcal U_X\cap\operatorname{rev}_{h_n}(\mathcal V_Y),\\
 |\mathcal U_{X,Y}|&=\min\{d_n,|\mathcal U_X\cap\operatorname{rev}_{h_n}(\mathcal V_Y)|\}.
\end{aligned}
\]
Here reversal acts elementwise. Retain the indices
\[
 \mathcal U:=\mathcal E\cup\bigcup_{X,Y\subseteq\Sigma}\mathcal U_{X,Y},
 \qquad |\mathcal U|\le2m+16d_n.
\]
Within each type choose identical matchings and selections.
At equal priority put retained indices first. For any
omitted $u$ of type $(X,Y)$ and $e\in\mathcal W_u$,
\[
 |\mathcal U_{X,Y}|=d_n,\qquad
 \eta_v(e)=\eta_u(e)\quad(v\in \mathcal U_{X,Y}).
\]
Thus at least $d_n$ entries precede $(u,e)$.

For each retained $u$, partition each side into the eight lists
\[
 \{z:\chi(z)=c,\ \mathcal B_u(z)=D\},
 \qquad c\in\Sigma,\quad D\subseteq\Sigma.
\]
Order left vertices by $A^{\mathrm{rev}}$ and right vertices
by $B$ within each list. Initially use $\mathcal Y(u)$ on the left
and $\mathcal X(u)$ on the right, obtained by querying the two
interval partitions before removing $\mathcal E$.
For $s_i\ge h_n+2$ the additional exclusions are exactly
\[
\begin{aligned}
 P_i=aubv&\implies a\notin\mathcal B_u((\mathrm R,bB))
                 &&(B\in v\Sigma^*),\\
 S_i=waub&\implies b\notin\mathcal B_u((\mathrm L,Aa))
                 &&(A\in\Sigma^*w).
\end{aligned}
\]
In the indicated orders each condition on $A$ or $B$ is a
dyadic interval. There are at most $2m$ such intervals.
Sweep their endpoints separately for each graph, side and
vertex color, counting exclusions of each bit. The resulting
lists contain $\mathcal O(|\mathcal U|+m)$ intervals in total.
Store cumulative interval sizes in each list. Binary search
then recovers a vertex of given rank in $\mathcal O(\log(m+1))$
time.

If $f_u<g_u$, apply \eqref{eq:transpose}, so that
\[
 L_a(u)=\sum_b R_{ba}^{\mathrm{orig}}(u),\qquad
 R_a(u)=\sum_b L_{ba}^{\mathrm{orig}}(u),
\]
where $\mathrm{orig}$ denotes the original orientation.
In either case choose $a\in\arg\max_{c\in\Sigma}R_c(u)$. Swap left colors
if $L_a(u)<L_{\bar a}(u)$ and choose the right swap maximizing
\eqref{eq:capacity}, as in Lemma~\ref{lem:local}. Break ties
in favor of $0$ or the identity. A swap exchanges the list labels
$c=0,1$ on its side. Record the swaps in the original
orientation. For each $s_i\ge h_n+2$, write
\[
 P_i=cudv,\qquad S_i=wc'u'd',\qquad |u|=|u'|=h_n,
\]
where $c,d,c',d'\in\Sigma$. Apply the recorded right swap
at $u$ to $P_i$ and the left swap at $u'$ to $S_i$.
Shorter pairs are fixed by both maps.

Use primes for the lists after the swaps.
Pair the first $k_u$ free left vertices of color $a$ with
the first $k_u$ right vertices accepting only $a$, where
$k_u$ is given by \eqref{eq:single-free}. This gives
$\mathcal M_u^{(1)}$. Pair the first $g_u$ remaining free
left vertices with all free right vertices to obtain
$\mathcal M_u^{(2)}$. For each $(a,b)$ separately, delete
from $(V_L^{ab})'(u)$ and $(V_R^{ab})'(u)$ the endpoints
of $\mathcal M_u\cap(E_u^{ab})'$. Pair the remaining
vertices in order up to the smaller cardinality. This gives
$\mathcal W_u$ by \eqref{eq:capacity}.

Concatenate lists in lexicographic order of their labels,
identifying $D$ with its two membership bits. Pairing two
lists by rank produces blocks of the form
\[
 \{(x_{i+j},y_{k+j}):0\le j<r\},
\]
where $x_i,y_k$ denote vertices by rank in their original
lists. A list of $q$ vertices has rank interval $[1,q+1)$
regardless of the number of intervals of binary values.
Pairing two sequences of $s$ and $t$ rank
intervals produces at most $s+t$ blocks, since each block
exhausts an interval or ends the pairing. Deleting its
endpoints splits at most one interval per side. The two
matching stages and four color pairs therefore require
$\mathcal O(1)$ blocks per graph, independently of $Q$.

Order retained blocks by decreasing priority, then by $u$
and creation order, processing color pairs lexicographically.
Restore the original side order when forming $\Phi_u(e)$.
Expand only the first $d_n$ edges. The $16$ searches cost
$\mathcal O(m(h_n+1)+d_n)$ in total. Sorting endpoints and
blocks, looking up swaps and recovering the selected vertices
cost $\mathcal O(m\log(m+1))$, since $d_n\le m$ and $h_n<2k_0$.
\end{IEEEproof}

\subsection{Running Time}\label{sec:runtime}

\begin{IEEEproof}[Proof of Corollary~\ref{cor:algorithm}]
Let $L_*$ be the largest short length, or zero if none.
Since $L_*<2k_0$, all short strings, ranks and masses scaled
by $2^{L_*}$ fit in a constant number of machine words.
Each call has at most $m$ entries. Forming the lists
$\mathcal I_n$, computing partial sums and constructing or
lifting the initial pairs cost $\mathcal O(m)$ per call.

By Lemma~\ref{lem:implicit}, each extension costs
$\mathcal O(m\log(m+1))$.
Let $\operatorname{Rounds}(L)$ be the maximum number of extension rounds,
including recursive calls, for maximum length at most $L$.
A nonrecursive call uses at most $L$ rounds. In the
recursive case the child ends at $J-1$ and the parent
resumes at $J$. Since $\operatorname{Rounds}(0)=0$, the
term $J=1$ also covers a nonrecursive call. For $L\ge1$,
induction gives
\[
\begin{aligned}
 \operatorname{Rounds}(L)&\le
 \max_{1\le J\le L}\{\operatorname{Rounds}(J-1)+L-J+1\}\\
 &\le\max_{1\le J\le L}\{(J-1)+L-J+1\}=L.
\end{aligned}
\]
There are at most $L_*+1$ calls. The two tables in
\eqref{eq:markcost} cost $\mathcal O(m)$ to fill and scan.
Each short word (with its length) and each long-word triple
occupies $\mathcal O(1)$ machine words. Thus input expansion
into a list of lengths and output of the representation
take $\mathcal O(m)$ time. The total time is
\[
 \mathcal O\bigl(m+mL_*\log(m+1)\bigr)
 =\mathcal O(m\log^2 m).
\]
\end{IEEEproof}

\section{Mean and Pointwise Redundancy}\label{sec:redundancy}

Let $\boldsymbol p=(p_1,\ldots,p_m)$ be a probability
distribution on $\{1,\ldots,m\}$, with $p_1\ge\cdots\ge p_m$.
Put
\[
 I_+:=\{i:p_i>0\},\qquad m_+:=|I_+|,\qquad d:=m-m_+.
\]
Thus $I_+=\{1,\ldots,m_+\}$. Fix an injection
\[
 x:\{1,\ldots,m\}\to\Sigma^+,\qquad i\mapsto x_i.
\]
Put $\mathcal C:=\{x_i:1\le i\le m\}$ and $\ell_i:=|x_i|$.
Redundancies refer to this assignment of codewords.
Define the pointwise, maximum and mean redundancies by
\begin{equation}\label{eq:redundancy}
\begin{aligned}
 r_i&:=\ell_i+\log_2 p_i=\log_2(p_i2^{\ell_i})\quad(i\in I_+),\\
 R_\infty(\mathcal C)&:=\max_{i\in I_+}r_i,\\
 R(\mathcal C)&:=\sum_{i\in I_+}p_i r_i
 =\sum_{i\in I_+}p_i\ell_i-H(\boldsymbol p),
\end{aligned}
\end{equation}
where $H(\boldsymbol p):=-\sum_{i\in I_+}p_i\log_2 p_i$.
For lengths on $I_+$ write $R_\infty,R$ and put
\[
 K_+:=\sum_{i\in I_+}2^{-\ell_i},\qquad
 n_s^+:=|\{i\in I_+:\ell_i=s\}|.
\]

Known upper bounds on the minimum mean redundancy of
binary fix-free codes include $8/3-\log_2 3$ \cite{kk} and one bit
\cite{kkg}. Averages over sources of fixed alphabet size
are studied in \cite{kkzn}. We bound $R$ and $R_\infty$
for the same code.

\subsection{Rounding and Shortening}

For $0<a<1$ and $i\in I_+$, let
\[
 m_i:=\lceil-\log_2(a p_i)\rceil,\qquad w_i:=2^{-m_i}.
\]
Then $a p_i/2<w_i\le a p_i$, so
\[
 \sum_{i\in I_+} w_i\le a,\qquad
 \max_{i\in I_+}(m_i+\log_2 p_i)<\log_2(2/a).
\]
For $a=5/8$, Yekhanin's construction
\cite[Th.~2]{yekhanin} gives the mean bound $R<4-\log_2 5$.
These lengths also satisfy $R_\infty<4-\log_2 5$.
For $a=2/3$ we obtain $R_\infty<\log_2 3$.
Shortening $m_i$ by one increases $K_+$ by $w_i$ and
decreases $R$ by $p_i$. This motivates ordering the indices
by $p_i/w_i$.
Define
\begin{equation}\label{eq:rho}
 \rho(a):=\log_2\frac{2}{a\,\mathrm e\ln 2},\qquad a>0.
\end{equation}
Incredibly, here $\rho(1)$ is Gallager's constant for Huffman codes
\cite{gallager}. An identical term is studied in a related bound for binary
Fano coding \cite{fano}.

\begin{lemma}\statementlabel{lem:round}
For $0<a<1$ there are positive integer lengths on $I_+$ with
$K_+\le a$ and
\begin{equation}\label{eq:round}
 R_\infty<\log_2(2/a),\qquad R<\rho(a)+p_1.
\end{equation}
If $a p_1<1/4$ and $a>1/8$, the same lengths satisfy
$R<\rho(a-1/8)$.
\end{lemma}

\begin{IEEEproof}
Put $c_i:=p_i/w_i$ for $i\in I_+$. Let $\pi$ be a permutation of
$I_+$ such that
\[
 2/a>c_{\pi(1)}\ge\cdots\ge c_{\pi(m_+)}\ge1/a.
\]
For $0\le t\le m_+$, define
\[
 D_t:=\{\pi(k):1\le k\le t\},\qquad
 K_t:=\sum_{i=1}^{m_+} w_i+\sum_{i\in D_t}w_i.
\]
Since $K_0\le a<2K_0=K_{m_+}$, there is a unique
$t\in\{0,\ldots,m_+-1\}$ with $K_t\le a<K_{t+1}$.
Set
\[
 j:=\pi(t+1),\qquad \theta:=c_j,\qquad
 \ell_i:=m_i-\mathbf 1_{\{i\in D_t\}}\quad(i\in I_+).
\]
Then
\[
 K_+=\sum_{i\in I_+}2^{-\ell_i}=K_t\le a< K_{t+1}=K_+ +w_j.
\]
In particular, $2^{-\ell_i}\le K_+<1$, so $\ell_i\ge1$.
By the ordering of the $c_i$,
\[
 p_i2^{\ell_i}=
 \begin{cases}
 c_i/2\in[\theta/2,1/a),& i\in D_t,\\
 c_i\in[1/a,\theta],& i\in I_+\setminus D_t.
 \end{cases}
\]
Thus $\theta/2\le p_i2^{\ell_i}\le\theta$ for $i\in I_+$, with
equality on the right at $i=j$. Hence
\[
 R_\infty=\log_2\theta<\log_2(2/a).
\]
Put $z_i:=\theta/(p_i2^{\ell_i})\in[1,2]$. By concavity,
\[
 \log_2 z_i\ge (2-z_i)\log_2 1+(z_i-1)\log_2 2=z_i-1.
\]
Consequently,
\[
\begin{aligned}
 R&=\log_2\theta-\sum_{i\in I_+} p_i\log_2 z_i\\
  &\le 1+\log_2\theta-\sum_{i\in I_+} p_i z_i
   =1+\log_2\theta-\theta K_+.
\end{aligned}
\]
For $b>0$, the function $z\mapsto1+\log_2 z-bz$ on
$(0,\infty)$ attains its maximum $\rho(b)$ at
$z=1/(b\ln 2)$. Therefore
\[
 R\le\rho(b)+\theta(b-K_+)\qquad(b>0).
\]
Taking $b=a$ and using $a-K_+<w_j$ gives
\[
 R<\rho(a)+\theta w_j=\rho(a)+p_j\le\rho(a)+p_1.
\]
If $ap_1<1/4$ and $a>1/8$, then
\[
 2^{-m_j}=w_j\le ap_1<1/4
 \implies m_j\ge3
 \implies a-K_+<1/8.
\]
Taking $b=a-1/8\in(0,K_+)$ gives $R<\rho(a-1/8)$.
\end{IEEEproof}

\begin{corollary}\statementlabel{cor:redundancy}
Every finite source admits a binary fix-free code $\mathcal C$ with
\begin{equation}\label{eq:p1}
\begin{aligned}
 R_\infty(\mathcal C)&<\log_2 3,\\
 R(\mathcal C)&<p_1+\rho(2/3)<p_1+0.6711.
\end{aligned}
\end{equation}
\end{corollary}

\begin{IEEEproof}
Take $(\ell_i)_{i\in I_+}$ from Lemma~\ref{lem:round} with
$a=2/3$. Since $K_+$ is dyadic, $K_+\le2/3$ implies $K_+<2/3$.
For $d\ge1$ put
\[
 s:=\left\lceil\log_2\frac{d}{2/3-K_+}\right\rceil,\qquad
 \ell_{m_+ + j}:=s\quad(1\le j\le d).
\]
Then
\[
 \sum_{i=1}^m 2^{-\ell_i}=
 \begin{cases}
 K_+,&d=0,\\
 K_+ +d2^{-s},&d\ge1
 \end{cases}
 \ \le\tfrac23.
\]
Theorem~\ref{th:main} realizes these lengths. The bounds
follow from \eqref{eq:round} and
$\rho(2/3)=\log_2(3/(\mathrm e\ln 2))<0.6711$.
\end{IEEEproof}

\subsection{Prescribing Short Words}

For $p_1<3/8$, Lemma~\ref{lem:round} gives
$R<\rho(2/3-1/8)=\rho(13/24)<1$. For larger $p_1$
we use two cases of Yekhanin's construction
\cite[proof of Th.~1, cases 1 and 2]{yekhanin}.

\begin{lemma}\statementlabel{lem:short}
If $K(\boldsymbol n)\le3/4$ and either $n_1=1$ or
$n_2\ge2$, a binary fix-free code realizes $\boldsymbol n$.
\end{lemma}

\begin{IEEEproof}
If $n_2=3$, any three two-bit words suffice. Otherwise
choose the initial code $\mathcal D$ of mass $1/2$ as follows.
For $x=b_1\cdots b_s$ the last column describes the
candidates at every remaining length.
\[
\begin{array}{c|c|c|l}
 &\mathcal D& s &\text{Conditions}\\ \hline
 n_1=1&\{0\}&\ge2& b_1=b_s=1\\
 n_2=2&\{00,11\}&\ge3& b_1\ne b_2,\ b_{s-1}\ne b_s
\end{array}
\]
Each row leaves $2^{s-2}$ candidates. In the second row
at $s=3$ these are $010,101$.

Let $\mathcal C\supseteq\mathcal D$ be fix-free and realize
$\boldsymbol n_{<s}$. Put $W:=\mathcal C\setminus\mathcal D$
and $\nu:=K(W)$. For $w\in W$ of length $j<s$,
\[
\begin{aligned}
 |\mathcal A_s(\mathcal D)\cap w\Sigma^{s-j}|&\le2^{s-j-1},\\
 |\mathcal A_s(\mathcal D)\cap\Sigma^{s-j}w|&\le2^{s-j-1}.
\end{aligned}
\]
Indeed, in the first intersection the last bit is determined
by the preceding bits. In the second the first bit is
determined by the following bits. Thus
\[
\begin{aligned}
 2^{-s}|\mathcal A_s(\mathcal C)|
 &\ge\tfrac14-2^{-s}\sum_{w\in W}2^{s-|w|}=\tfrac14-\nu\\
 &\ge K(\boldsymbol n)-K(\mathcal C)\ge n_s2^{-s}.
\end{aligned}
\]
Adjoining any $n_s$ of these words realizes
$\boldsymbol n_{<s+1}$ and completes the induction.
\end{IEEEproof}

\subsection{Joint Bounds in Terms of the Largest Probability}

Let $p:=p_1$, $q:=1-p$ and define the binary entropy by
\[
 h(\xi):=-\xi\log_2\xi-(1-\xi)\log_2(1-\xi),
\]
with $0\log_2 0=0$.

\begin{theorem}\statementlabel{th:joint}
Every finite source admits a binary fix-free code $\mathcal C$ with
\begin{equation}\label{eq:joint}
 R_\infty(\mathcal C)<\log_2 3,\qquad R(\mathcal C)\le B(p),
\end{equation}
where
\begin{equation}\label{eq:profile}
 B(p):=
 \begin{cases}
  \min\{p+\rho(2/3),\rho(13/24)\},&0<p<3/8,\\
  2p+\tfrac74 q-h(p),&3/8\le p<5/8,\\
  p+3q-h(p),&5/8\le p\le1 .
 \end{cases}
\end{equation}
Moreover, $B(p)<1$ for $p<1$ and $B(1)=1$.
\end{theorem}

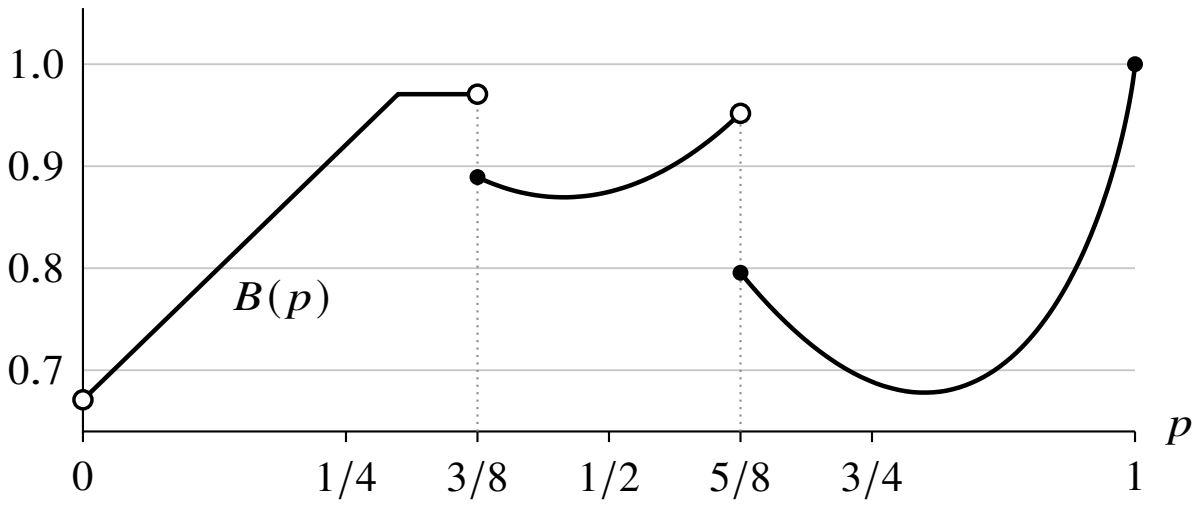
\begin{figure}[!t]
\centering
\begin{tikzpicture}[x=198pt,y=192pt,font=\footnotesize,
  declare function={
    hbin(\z)=-\z*log2(\z)-(1-\z)*(log2(max(0.001,128*(1-\z)))-7);
  }]
  \foreach \y in {0.7,0.8,0.9,1.0}{
    \draw[black!22,line width=0.35pt] (0,\y) -- (1,\y);
    \node[anchor=east] at (0,\y) {$\y$};
  }
  \draw (0,1.055) -- (0,0.64) -- (1,0.64);
  \foreach \x/\lab in {0/{0},0.25/{1/4},0.375/{3/8},0.5/{1/2},0.625/{5/8},0.75/{3/4},1/{1}}{
    \draw (\x,0.64) -- ++(0,-2pt) node[below] {$\lab$};
  }
  \node[anchor=west] at (1.01,0.64) {$p$};
  \draw[black!45,densely dotted] (0.375,0.64) -- (0.375,0.970594);
  \draw[black!45,densely dotted] (0.625,0.64) -- (0.625,0.951816);
  \draw[line width=0.85pt] (0,0.671034) -- (0.299560,0.970594) -- (0.375,0.970594);
  \draw[line width=0.85pt,domain=0.375:0.625,samples=42,variable=\x]
    plot (\x,{1.75+0.25*\x-hbin(\x)});
  \draw[line width=0.85pt,domain=0.612372:0,samples=85,variable=\t]
    plot ({1-\t*\t},{1+2*\t*\t-hbin(1-\t*\t)});
  \fill (0.375,0.889316) circle (1.5pt) (0.625,0.795566) circle (1.5pt)
        (1,1) circle (1.5pt);
  \draw[fill=white,line width=0.65pt] (0,0.671034) circle (1.7pt)
    (0.375,0.970594) circle (1.7pt) (0.625,0.951816) circle (1.7pt);
  \node at (0.19,0.770) {$B(p)$};
\end{tikzpicture}
\caption{Mean redundancy bound in bits as a function of the
largest symbol probability $p$. At each change of construction,
the filled circle gives the bound at that point.}
\label{fig:joint}
\end{figure}

\begin{IEEEproof}
First construct $\mathcal C_+:=\{x_i:i\in I_+\}$.
For $p<3/8$, $(2/3)p<1/4$. Lemma~\ref{lem:round} with
$a=2/3$ gives $K_+\le2/3$, $R_\infty<\log_2 3$ and
$R<B(p)$. Apply Theorem~\ref{th:main}.
For $p=1$, take $x_1:=0$. Then $R=R_\infty=1$.

Suppose $3/8\le p<1$. For $\varnothing\ne I\subseteq\{2,\ldots,m_+\}$ put
\[
 v_I:=\sum_{i\in I}p_i,\qquad
 R_I:=\sum_{i\in I}\frac{p_i}{v_I}\log_2\frac{p_i2^{\ell_i}}{v_I}.
\]
Let $I_{>j}:=\{i:j<i\le m_+\}$ for $j=1,2$ and $R':=R_{I_{>1}}$.
By \eqref{eq:redundancy},
\begin{equation}\label{eq:conditional}
\begin{aligned}
 R(\mathcal C_+)&=p\ell_1+qR'-h(p),\\
 R_\infty(\mathcal C_+)<\log_2 3
 &\iff p_i2^{\ell_i}<3\quad(1\le i\le m_+).
\end{aligned}
\end{equation}

For $I\ne\varnothing$, the assignment
\begin{equation}\label{eq:tail}
 \ell_i:=2+\lceil\log_2(v_I/p_i)\rceil,\qquad i\in I,
\end{equation}
gives $4v_I\le p_i2^{\ell_i}<8v_I$. Hence
\[
 \sum_{i\in I}2^{-\ell_i}\le\sum_{i\in I}\frac{p_i}{4v_I}=\tfrac14,
 \qquad R_I<3.
\]
In particular, $v_I\le3/8$ implies $p_i2^{\ell_i}<3$ for all $i\in I$.

\emph{Case 1. $5/8\le p<1$.}
Set $\ell_1:=1$ and use \eqref{eq:tail} on $I_{>1}$.
Then $v_{I_{>1}}=q\le3/8$, $2p<3$ and
\[
 n_1^+=1,\qquad K_+\le\tfrac12+\tfrac14=\tfrac34.
\]
Lemma~\ref{lem:short} and \eqref{eq:conditional} give a code with
$R_\infty<\log_2 3$ and $R<p+3q-h(p)$.

\emph{Case 2. $3/8\le p<5/8$.}
If $\ell_i\le2$, then $p_i2^{\ell_i}\le4p<3$.
By \eqref{eq:conditional},
\[
 R(\mathcal C_+)\le B(p)
 \iff R'\le\tfrac74+(2-\ell_1)\frac{p}{q}.
\]
Put $q':=q-p_2$ and $\xi:=q'/q$, so $p_2/q=1-\xi$.

\emph{2a. $\xi>3/5$.}
Set $\ell_1:=2$. Apply Lemma~\ref{lem:round} with $a=5/12$
to $(p_i/q)_{i\in I_{>1}}$. Since $K_+\le1/4+5/12=2/3$,
Theorem~\ref{th:main} realizes these lengths. Moreover,
\[
\begin{aligned}
 p_i2^{\ell_i}&<2q/a\le3\qquad(i\in I_{>1}),\\
 R'&<\rho(5/12)+p_2/q<\rho(5/12)+2/5\\
   &<1.749106<7/4.
\end{aligned}
\]

\ifCLASSOPTIONtwocolumn\balance\fi
\emph{2b. $1/12\le \xi\le3/5$.}
Set $(\ell_1,\ell_2):=(2,2)$ and use \eqref{eq:tail} on $I_{>2}$.
Then $v_{I_{>2}}=q\xi\le(5/8)(3/5)=3/8$. Since $n_2^+\ge2$
and $K_+\le2\cdot2^{-2}+1/4=3/4$, Lemma~\ref{lem:short}
realizes these lengths. Moreover,
\[
\begin{aligned}
 R'&=2(1-\xi)+\xi R_{I_{>2}}-h(\xi)\\
   &<2+\xi-h(\xi).
\end{aligned}
\]
By concavity,
\[
 h(\xi)-\xi\ge\min_{y\in\{1/12,3/5\}}(h(y)-y)>1/4.
\]
Hence $R'<7/4$.

\emph{2c. $0\le \xi<1/12$.}
For $q'>0$ let $(y_i)_{i\in I_{>2}}$ be the code of
Corollary~\ref{cor:redundancy} for $(p_i/q')_{i\in I_{>2}}$.
Take
\[
 x_1:=0,\qquad x_2:=11,\qquad x_i:=10y_i01\quad(i\in I_{>2}).
\]
The prefix $10$ and suffix $01$ exclude conflicts with
$0$ and $11$. For distinct $i,j\in I_{>2}$,
\[
\begin{aligned}
 x_i\in x_j\Sigma^*&\implies y_i\in y_j\Sigma^*,\\
 x_i\in\Sigma^*x_j&\implies y_i\in\Sigma^*y_j.
\end{aligned}
\]
Both conclusions contradict fix-freeness. For $i\in I_{>2}$,
\[
 p_i2^{\ell_i}=16p_i2^{|y_i|}<48q'=48q\xi<4q<3.
\]
Since $4p_2/q\le4$, we have
$\max_{i\in I_{>1}}(p_i/q)2^{\ell_i}\le4$ and $R'\le2$.
For $q'=0$ the two words $0,11$ alone give $R'=2$.
In either case $\ell_1=1$ and $R'\le2\le7/4+p/q$.

In Case 2c, Kraft's inequality gives
\[
 K_+=\tfrac12+\tfrac14+2^{-4}\sum_{i\in I_{>2}}2^{-|y_i|}
 \le\tfrac{13}{16}.
\]
Thus $K_+=K(\mathcal C_+)<1$ in all cases.
For $d\ge1$ choose $s\ge2\max_{i\in I_+}\ell_i$ with
$2^s(1-K_+)^2\ge d$. The prefix and suffix constraints
involve disjoint bit positions, so
\[
 |\mathcal A_s(\mathcal C_+)|=2^s(1-K_+)^2\ge d.
\]
Choose distinct $x_{m_+ + 1},\ldots,x_m$ in this set.
By \eqref{eq:redundancy} both redundancies are unchanged.

Finally, $B(p)\le\rho(13/24)<1$ for $0<p<3/8$.
By concavity of $h$, for $3/8\le p<5/8$,
\[
 B(p)=\tfrac74+\tfrac p4-h(p)
 \le\tfrac{61}{32}-h(3/8)<1.
\]
For $5/8\le p<1$, strict concavity gives
\[
 h(p)>2q\,h(1/2)+(1-2q)h(1)=2q.
\]
Thus $B(p)<p+q=1$, and $B(1)=1$.
\end{IEEEproof}

The same code satisfies \eqref{eq:p1}, since
$p+\rho(2/3)>1$ for $p\ge3/8$.
For example, Fig.~\ref{fig:joint} gives
$B(4/5)=7/5-h(4/5)<0.679$ bits.

\emph{Sharpness.} For $\boldsymbol p=(1-\delta,\delta)$
every code with positive lengths satisfies
\[
 R(\mathcal C)\ge1-h(\delta)\to1^-
 \qquad(\delta\to0^+).
\]
Thus the universal constant one is optimal even for binary
sources.

\ifCLASSOPTIONtwocolumn\else\clearpage\fi

\end{document}